\documentclass[preprint,5p,times,twocolumn]{elsarticle}

\usepackage{framed}
\usepackage{multicol}
\usepackage{nomencl}
\makenomenclature
\renewcommand*\nompreamble{\begin{multicols}{2}}
\renewcommand*\nompostamble{\end{multicols}}
\usepackage{amsmath}
\usepackage{amssymb}
\usepackage{amsthm}
\usepackage{graphicx}
\usepackage{xcolor}
\usepackage{caption}
\usepackage{subcaption}
\usepackage{amsmath}
\usepackage{mathrsfs}
\usepackage{algorithm}

\usepackage{algpseudocode}
\usepackage{float}
\usepackage{multirow}
\usepackage{rotating}
\usepackage[ruled,vlined,algo2e]{algorithm2e}
\usepackage[utf8]{inputenc}
\usepackage[switch]{lineno}

\journal{Neurocomputing}

\begin{document}

\begin{frontmatter}

\title{Nonlinear model predictive control of wave energy converters based on a novel inverted StableFormer network}

\author[label1]{Yongxiang Lei}
\ead{Yongxiang.Lei@warwick.ac.uk}
\author[label1]{Hongyang Dong}
\ead{Hongyang.Dong@warwick.ac.uk}
\address[label1]{Intelligent Control \& Smart Energy (ICSE) Research Group, School of Engineering, University of Warwick, Coventry, CV4 7AL, UK}
\author[label1]{Xiaowei Zhao\corref{cor2}}
\ead{xiaowei.zhao@warwick.ac.uk}
\cortext[cor2]{Corresponding author}

\begin{abstract}
Accurate and reliable wave excitation moment predictions provide critical information essential for improving energy harvesting and efficiency in wave energy converters (WECs). This study presents a novel transformer-based architecture, StableFormer, designed to generate stable and accurate wave excitation moment predictions that provide reliable insights for nonlinear control operations of floating WECs. First, a novel ensemble transformer network approach is proposed to implement accurate and stable wave excitation moment prediction. Second, to serve for the nonlinear control in the base forecasts, a full-scale comprehensive framework is presented. Third, a practical short-term forecasting performance is thoroughly evaluated, along with its impact on the control system. In addition, the long-term forecasting performance, which explores the upper performance limits of nonlinear wave energy converters, is employed to highlight the advantages of the StableFormer. Sensitivity analyses on various prediction hyperparameters are performed on competitive prediction models. Extensive experiments using WEC-Sim simulations and six WaveStar datasets demonstrate that the proposed ensemble model provides outstanding accuracy and stability in wave excitation forecasting. Furthermore, StableFormer's stable and accurate wave forecasting significantly ensures the performance of inherited nonlinear control models and maximizes energy absorption objectives. The forecasting effectiveness is validated through comparisons with several competitive machine learning models, establishing StableFormer as a robust solution for maximizing energy efficiency in wave systems.
\end{abstract}


\end{frontmatter}

\section{Introduction}
\label{sec1}
Wave energy is a pivotal component of the renewable and sustainable energy resources, essential not only for high-density but also for providing balance of electronic distribution. Wave energy is recognized as a critical role in the global low-carbon electricity goal and future energy landscape \cite{robertson2020renewable}, \cite{antonio2010wave}. A wave energy converter (WEC) is the primary technology used to capture energy from ocean waves. To optimize energy absorption, significant efforts have been dedicated to developing control methods that manage the WEC's energy conversion \cite{coe2021practical}. Maximum energy extraction is achieved when the WEC's velocity is in precise phase alignment with the excitation force. However, external noise can disrupt this synchronization, causing the WEC to dissipate energy rather than generate it. Therefore, the foremost objective of control systems must be the accurate estimation of the wave excitation force, followed by the development of strategies that ensure positive economic returns, allowing the WEC to function as an effective energy generator \cite{tom2018numerical,nguyen2017wave,bacelli2015nonlinear}.
\begin{table*}[ht]
\begin{framed}
\nomenclature[a0]{$Abbreviations$}{}
\nomenclature[a4]{ANN}{Artificial Neural Network}
\nomenclature[a4]{BNN}{Bayesian Neural Network}
\nomenclature[a70]{CNN}{Convolutional Neural Network}
\nomenclature[a9]{DL}{Deep Learning}
\nomenclature[b00]{DeepAR}{Deep Auto-regressive Encoder}
\nomenclature[b01]{FFM}{Feature Fusion Module}
\nomenclature[b3]{GRU}{Gated Recurrent Network}
\nomenclature[b3]{GPR}{Gaussian Process Regression}
\nomenclature[b4]{LAM}{Linear Attention Mechanism}
\nomenclature[b6]{LSTM}{Long Short-Term Memory}
\nomenclature[b7]{MAE}{Mean Absolute Error}
\nomenclature[b8]{ML}{Machine Learning}
\nomenclature[b9]{MLE}{Maximum Likelihood Estimation}
\nomenclature[c0]{MLP}{Multilayer Perceptron}
\nomenclature[c8]{MSE}{Mean Square Error}
\nomenclature[c1]{NREL}{National Renewable Energy Laboratory}
\nomenclature[c2]{NMPC}{Nonlinear Model Predictive Control}
\nomenclature[c4]{PTO}{Power Take-Off}
\nomenclature[c3]{RNN}{Recurrent Neural Network}
\nomenclature[c5]{RMSE}{Root Mean Square Error}
\nomenclature[c5]{ReLU}{Rectified Linear Unit}
\nomenclature[c7]{SNL}{Sandia National Laboratories}
\nomenclature[d4]{TCN}{Temporal Convolutional Network}
\nomenclature[d5]{Transformer}{Transformer Algorithm}
\nomenclature[d6]{WEC}{Wave Energy Converter}
\nomenclature[d7]{WEC-Sim}{Wave Energy Converter Simulator}
\nomenclature[d8]{Wave-Star}{Prototype of Experimental WEC.}
\nomenclature[d9]{}{}
\nomenclature[f0]{$Symbols$}{}
\nomenclature[f10]{$\mathscr{D}$}{The degradation mapping function}
\nomenclature[f11]{$E_e$}{Energy}
\nomenclature[f2]{$f$,$g$}{The nonlinear mapping function}
\nomenclature[f3]{$F_{exc}$}{The excitation moment}
\nomenclature[f10]{$\hat F_{exc}$}{The forecasting of excitation moment}
\nomenclature[f4]{$F_{pto}$}{The PTO moment}
\nomenclature[f5]{$\hat{F_h}$}{The high-fidelity approximation}
\nomenclature[f6]{$\mathscr{L}$}{The loss function}
\nomenclature[f7]{$N_p$}{The prediction step for NMPC}
\nomenclature[f8]{$n$}{The number of flow field pairs in the test set}
\nomenclature[f9]{$P$}{The power}
\nomenclature[k1]{$J$}{the objective function}
\nomenclature[k2]{$ \eta $}{the wave elevation}
\nomenclature[k3]{$\theta$, $\dot \theta$, $\ddot \theta$}{the angular displacement, angular velocity, and acceleration}
\printnomenclature
\end{framed}
\end{table*}

Accurate wave excitation moment forecasting stabilizes the wave energy converter and improves energy control \cite{diehl2005real}. The conventional wave energy excitation moment approaches are mainly focusing on the short-term prediction. However, the long-term information are essential for the stability and control, which has been ignored in previous study \cite{faedo2017optimal}. In addition, performance on traditional wave prediction methods such as auto-regressive model, have the long-tail error accumulation and also the limited short-term performance \cite{hals2011comparison}, \cite{maria2019control}, \cite{nguyen2016experimental},\cite{ringwood2014energy}, \cite{ringwood2019wave}. Some extensions of auto-regressive model are also been applied in wave prediction tasks due to its simple implementation \cite{tom2018numerical}, \cite{tona2019energy}. \\

\indent On the other hand, the mainstream wave predictions are based on deterministic strategy, which lacks uncertainty consideration and accumulates the error in the recursive multi-step prediction \cite{nguyen2018short}, \cite{fusco2010short}, \cite{fusco2011model}. Some recent works about energy absorption are reported in \cite{garcia2021experimental},\cite{fusco2011study}, \cite{liu2019deterministic}. The implementation of the moment-based receding-horizon control method to maximize energy harvest in wave energy converters is reported in \cite{faedo2020receding} and \cite{cunningham2019excitation}, however, the accurate estimation of wave excitation moment is crucial to ensuring optimal controller performance.

Many existing works focus on Kalman-filter-based estimation and short-horizon forecasting of the hydrodynamic wave excitation force, and these approaches have been practically implemented with satisfactory performance \cite{pena2020hydrodynamic}, \cite{zhang2019robust}. For example, Zhan et al. further incorporate noncausal information into optimal control for wave energy conversion. However, their scheme depends heavily on an accurate state-space model to compute the optimal PTO control input and typically requires considerable computational resources \cite{zhan2018linear}. An alternative enhancement is reported in \cite{abdelkhalik2016estimation}, where pressure measurements are integrated into the feedback loop to improve excitation-force estimation. This, however, requires installing an additional pressure sensor, which increases cost and may introduce extra measurement noise. Inspired by \cite{polyakov2011nonlinear}, we consider introducing nonlinear controller design within an otherwise linear-system framework, aiming to improve performance over a fixed time interval while maintaining stability. Additional studies on wave-excitation force estimation can be found in \cite{pena2018estimation}, \cite{wang2021investigation}, \cite{harokopus1991surface}, \cite{abdelrahman2016estimation}. Pena et al. also conducted a systematic investigation of excitation-force estimators and provided comparative evaluations for wave-energy devices \cite{pena2019critical}.

More recently, prediction of the wave-excitation moment has attracted increasing attention in the wave energy converter community. As real-time constraints become more stringent in practical deployments, intelligent predictors have been explored to better meet online prediction requirements \cite{zhang2016effects}, \cite{ling2015real}, \cite{guo2018numerical}, \cite{faedo2021simple}. Further discussions on wave-excitation force prediction are available in \cite{liao2020generic}, \cite{hillis2020real}, \cite{garcia2017excitation}, \cite{bonfanti2020real}.

Nonlinear wave excitation moment predictions are omnipresent in all real-world scenarios \cite{ghafari2021numerical}. The model was a numerical time model applied to a three-dimensional point absorber and the results showed the dynamical properties of the hemisphere oscillating system \cite{zurkinden2014non}. \cite{shi2019wave} studied the estimation and forecasting of the wave excitation force to maximize power conversion using the Wavestar device.  Some other wave excitation moment-related works are reviewed in literature \cite{fusco2010short}, \cite{deo1998real}, \cite{anderlini2017reactive}, \cite{pena2018short}, \cite{shi2018short}, \cite{zhang2022phase}. Further, the variants of Transformer have been tremendously applied in many large-sclae prediction tasks, However, their methods are mainly the other domains, the excitation moment forecasting kept unfocused \cite{wang2024dynamic}, \cite{wang2018review}, \cite{zhan2022fast}. In \cite{mahmoodi2022wave}, a summary of those frameworks'  advantages are summarized in Table \ref{tab:literature}).

\begin{table*}[ht]\small
\caption{State-of-the-art literature review for the wave prediction and control}
\centering
\label{tab:literature}
\begin{tabular}{llllll}
\hline
Ref & Prediction/Control & Robustness & Full-scale & Characteristics  & Generalization\\
                      \hline
\cite{ahmed2024hybrid}                   & predictive-only  & Yes    & No       & Data-Driven  & Feasible   \\
\cite{gao2023dynamic}                   & predictive-only  & Yes    & Yes       & Data-Driven  & Infeasible  \\
\cite{gao2023significant}                   & predictive-only  & Yes    & No       & Data-Driven  & Infeasible  \\
\cite{maria2019control}                  & control-only     & No    & No       & Model-driven  & Infeasible   \\
\cite{zhang2022phase}                 & control-only     & Yes    & No       & Data-driven  & Feasible  \\
\cite{mahmoodi2022wave}                   & predictive-only  & No    & No       & Data-driven  & Infeasible  \\

\cite{pena2018short}                   & predictive-only  & No    & No       & Data-driven  & Infeasible  \\
\cite{anderlini2017reactive}                  & control-only     & No    & No       & Model-driven  & Infeasible   \\
\cite{gamagedara2024delayed}                 & control-only     & Yes    & No       & Model-driven  & Infeasible  \\
\cite{deo1998real}                   & predictive-only  & No    & No       & Data-driven  & Infeasible  \\
\cite{shi2019wave}                  & predictive-only     & No    & No       & Data-driven  & Infeasible   \\
\cite{kazemi2024longitudinal}                 & control-only     & No    & No       & Model-driven  & Infeasible  \\

\cite{bonfanti2020real}                   & predictive-only  & No    & No       & Data-driven  & Infeasible  \\
\cite{zhang2024lstm}                   & predictive-only  & No    & No       & Data-driven  & Infeasible  \\
\cite{alizadeh2024multivariate}                   & predictive-only  & No    & No       & Data-driven  & Infeasible  \\
\cite{yang2024short}                   & predictive-only  & No    & No       & Data-driven  & Infeasible  \\
\cite{wang2024hybrid}                   & predictive-only  & No    & No       & Data-driven  & Infeasible  \\
\cite{li2024regional}                   & predictive-only  & No    & No       & Data-driven  & Infeasible  \\
\cite{ahmed2024hybrid}                   & predictive-only  & No    & No       & Data-driven  & Infeasible  \\
\cite{garcia2017excitation}                   & predictive-only  & No    & No       & Data-driven  & Infeasible  \\
\cite{hillis2020real}                  & predictive-only     & Yes    & No       & Data-driven  & Infeasible   \\
\cite{rasul2021autoregressive}                 & predictive-only     & Yes    & No       & Data-driven  & Infeasible  \\
\cite{zhang2019robust}                 & predictive-only     & Yes    & Yes       & Data-driven  & Feasible  \\

\cite{liao2020generic}                   & control-only  & No    & No       & Model-driven  & Infeasible  \\
\cite{faedo2021simple}                   & predictive-only  & Yes    & Yes       & Data-driven  & Infeasible  \\
\cite{pena2019critical}                  & predictive-only     & No    & No       & Data-driven  & Infeasible   \\
\cite{pena2018estimation}                 & predictive-only     & No    & No       & Data-Driven  & Infeasible  \\
\cite{zhan2018linear}                  & control-only     & No    & No       & Model-driven  & Infeasible   \\
\cite{faedo2020receding}                 & control-only     & Yes    & No       & Model-driven  & Infeasible  \\

\cite{fusco2010short}                  & predictive-only     & Yes    & Yes       & Data-driven  & Feasible   \\
\cite{nguyen2018short}                 & control-only     & Yes    & No       & Model-driven  & Infeasible  \\
\cite{lei2024wave}                     &full-scale      & Yes   & Yes       & Data-Model-Driven  & Feasible \\
\hline
\end{tabular}
\end{table*}

This study develops a new wave-excitation moment prediction approach designed to overcome the aforementioned limitations. A novel forecasting framework based on Tranformer is proposed. All simulations and verifications are conducted using the WEC-Sim platform, developed by the National Renewable Energy Laboratory (NREL) and Sandia National Laboratories (SNL). Different from the previous deterministic works, this work explores the implementation of both
short-term and long term forecasting tasks, which can serve as the predictor of nonlinear model predictive control. In particular, this work investigates, for the first time, the stable and accurate wave moment forecasting, for the nonlinear model predictive control, thus stabilizes the PTO instantaneous power and absorbed energy.  The proposed StableFormer implements a more accurate real-time prediction and stable short-and-long forecasting. To this end, a full-scale prediction control framework for WEC-Sim is given. Therefore, the main bullets of this paper are summarized as:\\
\indent $\bullet$ Compared with traditional conservative wave prediction methods [42], [43], [44], [45], a novel prediction model based on a stable inverted Transformer is proposed. The proposed prediction have a more accurate prediction performance than the other sota deep learning models. \\
\indent $\bullet$ Compared to LSTM and vanilla Transformer models, the proposed StableFormer significantly enhances training stability and forecasting robustness, reducing training loss oscillations and delivering more consistent long-term forecasting performance. \\

\indent $\bullet$ Under the same prediction step constraint, StableFormer demonstrates superior resilience, maintaining stable forecasting performance even as the history sequence length decreases. In contrast, other machine learning models show a significant drop in accuracy when relying on shorter historical data. StableFormer's performance declines more gradually, sustaining reliable forecasting output even with rapid reductions in the length of historical wave observations.\\
\indent $\bullet$ District from previous mainstream short-term prediction methods [25], [27], [30], [31], [32], [33], not limited by the prediction consideration, the presented a model that implements a stable and accurate wave excitation moment prediction, The prediction results offer informative guidance for the subsequent nonlinear model predictive control design. \\

\indent $\bullet$ The paper explores the both short-term and long-term forecasting performance.  In the practical application, the short-term downstream wave excitation moment forecasting is for meeting the basic forecasting requirement in the Wavestar experiments. While the long-term forecasting further explores the efficacy boundary in the side of performance improvement. Based on the proposed accurate prediction, The proposed StableFormer outperforms other competitive MLP, RNN, LSTM, villa Transformer, GRU and TCN in both side of short-term and long-term tasks. In addition, long-term forecasting significantly affects the control performance, and it is meaningful for the practical prediction and energy absorption. \\

The following of this paper is organized as follows. Sec. \ref{sec2} introduces some related problem discussions that are the foundation of our research. Sec. \ref{sec3} gives the methodology of different ML foundations which covers AR, RNN, GRU, LSTM, TCN, and Transformer. Sec. \ref{Sec4} formulates proposed StableFormer and full-scale framework. Sec. \ref{sec4} presents the wave excitation moment prediction results and its control performance. Finally, Sec. \ref{sec5} concludes the paper and gives some future exploration.
\section{Problem description}
\label{sec2}
\subsection{WaveStar system}
\begin{figure}[!htbp]
\centering
\includegraphics[width=\linewidth]{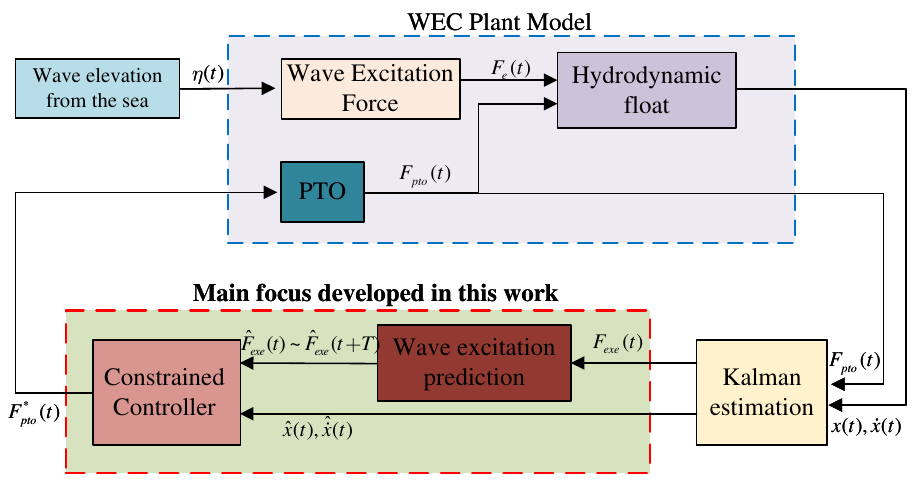}
\caption{The full framework of the wave energy conversion system.}
\label{fig:0}
\end{figure}

Figure \ref{fig:0} depicts the WaveStar model. The wave energy is sourced from the offshore sea, which transforms wave elevation to the wave excitation moment. The wave-induced excitation moment drives the float to respond in sync with the incoming wave phase, while the power-take-off (PTO) unit simultaneously harvests energy. Three main variables collected from the installed WEC plant sensors are float position $x(t)$, velocity $\dot x(t)$, acceleration $\ddot x(t)$. The main control variable of PTO is the force, which is denoted as ${F_{pto}}(t)$. Energy maximization is primarily achieved by matching the PTO oscillation frequency to that of the wave surface elevation.

The primary goal of a PTO system is to harvest the maximum possible wave energy and deliver it to the grid across a wide range of sea states. The electrical energy $E_e$ absorbed by the grid over a time horizon $T$ is defined as:
\begin{equation}
    {E_e} =  - \int_t^{t + T} {{P_e}} (\tau ){\rm{d}}\tau  =  - \int_t^{t + T} \Gamma  (\tau ){P_m}(\tau ){\rm{d}}\tau
    \label{eq1}
\end{equation}
where $P_e$ denotes the electrical power delivered to the grid, $P_m$ is the instantaneous hydromechanical power absorbed by the PTO system, the overall efficiency of the PTO system, and $\tau $ is the variable of integration. The negative sign in (\ref{eq1}) is because the energy is drawn from the WEC and thus, the maximization of the energy absorbed corresponds to a minimization of the control objective \cite{nguyen2016experimental}. The instantaneous hydromechanical absorbed power is given by:
\begin{equation}
    {P_m}(t) = {F_{pto}}(t)\dot \theta (t)
    \label{eq2}
\end{equation}
where $F_{pto}$ is the PTO moment and $\theta $ represents the angular velocity of the arm. To use standard nomenclature, $F_{pto}(t_k)$ is replaced by $u_k$. Substituting (\ref{eq2}) in (\ref{eq1}) the optimal control problem can be formulated as:
\begin{equation}
    {\min _u} - {E_e} = \int_t^{t + I} \Gamma  (\tau )u(\tau )\dot \theta (\tau ){\rm{d}}\tau
\end{equation}
\begin{equation}
\begin{array}{l}
{\min _u} - {E_e} = \int_t^{t + I} \Gamma  (\tau )u(\tau )\dot \theta (\tau ){\rm{d}}\tau \\
s.t.\left\{ \begin{array}{l}
{x_{k + 1}} = f({x_k},{u_k},{w_k})\\
{U_{\min }} \le {u_k} \le {U_{\max }}
\end{array} \right.
\end{array}
\end{equation}
The equivalent discrete-time optimization problem is given by:
\begin{equation}
\begin{array}{l}
\mathop {\min }\limits_{ui} J = \sum\limits_{i = 1}^{Np} {{\gamma _{k + i}}{u_{k + i - 1}}{{\dot \theta }_{k + i}}} \\
s.t\left\{ \begin{array}{l}
{x_{k + 1}} = f({x_k},{u_k},{w_k})\\
{U_{\min }} \le {u_k} \le {U_{\max }}
\end{array} \right.
\end{array}
\end{equation}
where $N_p$ is the prediction horizon. Equation (4b) represents the WEC dynamics, with the state  $x = {[\theta,\dot \theta,r]^T}$,$u_k$ is the control input, $w_k$ the discrete-time value for the excitation moment $M_{exc}$, and ${\gamma _k}$ the specific value for the PTO efficiency at time instant $t_k$, that is, $\Gamma \left( {{t_k}} \right) = {\gamma _k}$. Due to the reason that the output from the Kalman estimator is only the current instant excitation moment, the constrained controller needs to consider the further time step, so a wave excitation moment prediction model is critical before it is transformed to the control unit to maximize the energy maximum objective.

\subsection{Wave excitation moment forecasting}
In Wavestar model, wave excitation moment forecasting cannot be directly measured by the physical device. It is commonly estimated by Kalman filter. The wave excitation moment is linked with historical moment sequence, and coupled with many other variables, such as wave elevation and position. The direct estimation is built on the historical wave excitation moment, auto-aggressive model (AR), which has been widely used in many literature \cite{nguyen2018short}, \cite{fusco2010short}, \cite{garcia2021experimental}. Conventional auto-regressive (AR) formulations approximate the wave-excitation moment $M_{exc,k}$ at sampling instant $t_k$ as a finite linear combination of its previous samples with constant coefficients $a_i$. This compact representation effectively assumes that the predictive content of the wave field can be captured by a short, stationary, linear memory. In real sea conditions, however, wave-induced loads arise from a strongly correlated time series whose spectral characteristics and amplitude–phase relationships evolve over time; consequently, future excitation is intrinsically conditioned on the preceding temporal evolution. Restricting the dynamics to a low-order AR surrogate therefore tends to discard informative structures (e.g., long-memory dependence and time-varying phase), leading to approximation bias and reduced forecasting fidelity. In addition, AR-based predictors often rely on windowed estimation and filtering, which introduce an effective latency (phase lag) in the predicted signal; this delay propagates directly into the PTO control loop, deteriorating both prediction accuracy and control performance. For many PTO control strategies, it is also crucial to quantify the uncertainty associated with the predicted excitation, since uncertainty-aware decision making (e.g., robust or risk-sensitive control) can improve forecasting reliability and, ultimately, enhance energy absorption over a wide range of sea states. Motivated by these limitations, we develop an improved excitation forecasting model tailored to energy-maximizing PTO operation. Accordingly, under the standard energy-maximization objective, the wave-excitation-moment prediction problem can be formulated as:

 \textbf{Given:} The upstream time sequence wave excitation moment denoted as \[{{\bf{x}}_{{\bf{t - 1}}}} =  < {F_{exc}}(t - m - 1),{F_{exc}}(t - m),...,{F_{exc}}(t - 1) > \] where $t$ is the historical time window instant. $m$ is the historical total time interval for the further wave excitation moment prediction.

 \textbf{Predict:} The future time sequence wave excitation moment denoted as \[{{\bf{x}}_{\bf{t}}} =  < {F_{exc}}(t),{F_{exc}}(t + 1),...,{F_{exc}}(t + {N_p}) > \] where $N_p = T-t+1$ is the preceding horizon that is used as the nonlinear controller to obtain the maximum energy.

 The simplest way to implement the above goal is the auto-aggressive model, which also has been used in many Wecs.

\subsection{Wavestar modelling}
In our experimental design, we choose the Wavestar scaled device used in the WEC control competition. In this bench test, we choose Wavestar as the base model for testing our algorithm. For experimental practicality, a 1:20 geometrically scaled prototype of the full-scale device is adopted. As illustrated in Figure 1, the energy-capturing element is a hemispherical floater, whose response is measured concurrently using the installed wave gauges. The floater is mechanically coupled to a rigid rotating arm, which is pinned to the supporting structure at a fixed hinge (Point A). Assuming small-amplitude oscillations so that higher-order nonlinear effects can be neglected, the system dynamics can be expressed by the following equation of motion:
\begin{equation}
    \left( {J + {J_\infty }} \right)\ddot \theta (t) =  - {K_{hs}}\theta (t) - {b_v}\dot \theta (t) - {M_r}(t) - {M_{{\rm{exc }}}}(t){\rm{ }} + {M_{pto}}(t){\rm{ }}
\end{equation}
\begin{equation}
    \dot r(t) = {A_r}(t) + {B_r}\dot \theta (t)
\end{equation}
\begin{equation}
    {M_r}(t) = {C_r}(t) + {D_r}\dot \theta (t)
\end{equation}
where:
\begin{enumerate}
    \item $\theta $ is the angular displacement of the arm with respect to the equilibrium position, $\dot \theta $  and $\ddot \theta $ represent the angular velocity and angular acceleration of the arm.
    \item $J$ is the total mass moment of the inertia of the float and pivot arm.
    \item ${J_\infty }$ is the added mass moment of the inertia.
    \item ${K_{hs}}$is the hydrostatic coefficient,
    \item ${b_v}$ is a linear damping coefficient
    \item ${M_r}$ is the radiation moment.
    \item ${M_{exc}}$ is the excitation moment due to the incident wave
    \item ${M_{pto}}$ is the PTO moment (input to the system).
    \item $({A_r},{B_r},{C_r},{D_r})$ are the state space matrices used to approximate the radiation moment ${M_r}$ avoiding the direct computation of the convolution integral in time-domain simulation. The state vector \textcolor{red}{$\dot r(t)$} has no physical meaning but still contains information on the condition of the surrounding fluid \cite{fusco2010short}.
\end{enumerate}
\section{Foundations}
\subsection{Auto-regressive forecasting}
As stated in Section 2.2, the main forecasting task is formulated as a one-step-ahead prediction problem: given historical observation sequence up to time $t-1$, denoted by $x_{t-1}$, we aim to estimate the upcoming excitation state $x_t$. Within the classical autoregressive (AR) framework, $x_t$ is assumed to be adequately represented by a finite-order linear combination of its previous measurements. Specially, the excitation moment sample at time $t$ is approximated using the lagged observations ${F_{exc}}(t - 1),{F_{exc}}(t - 2),...,{F_{exc}}(t - m),{F_{exc}}(t - m - 1)$:
\begin{equation}
\begin{array}{l}
\label{arequation}
{F_{exc}}(t) = {a_1}{F_{exc}}(t - 1) + {a_2}{F_{exc}}(t - 2)\\
 +  \cdots  + {a_m}{F_{exc}}(t - m) + {a_{m + 1}}{F_{exc}}(t - m - 1) + v(t)
\end{array}
\end{equation}
where $({a_1},{a_2},...,{a_{m + 1}})$ are the parameters. $m+1$ is the order of the auto-regressive model, and $v(t)$ is the zero-mean white noise distribution. Consider that coefficients ${a_i},\forall i = 1,2,3...,m,m + 1$ at time $t$ are already calculated. So the best prediction of ${{\hat F}_{exc}}(t + T\left| t \right.)$ at time $t$ is:
\begin{equation}
\begin{array}{l}
{{\hat F}_{exc}}(t + T\left| t \right.) = {a_1}(t){F_{exc}}(t + T - 1|t)\\
 + {a_2}(t){F_{exc}}(t + T - 2|t) +  \cdots  + {a_m}(t){F_{exc}}(t + T - m|t)\\
 + {a_{m + 1}}(t){F_{exc}}(t + T - m - 1|t)
\end{array}
\end{equation}
where ${{\hat F}_{exc}}(t + T - i|t) = {F_{exc}}(t + T - i)$ if $t + T - i \le t$ or $t - i \le 0$.

Equation \ref{arequation} can be rewritten as a compact vector form as:
\begin{equation}
    {{\bf{x}}_{\bf{t}}} = {{\bf{x}}_{{\bf{t - 1}}}}^T{\bf{A}} + {\bf{v(t)}}
\end{equation}
where ${\bf{A}}={\left[ {{a_1},{a_2},...,{a_{m + 1}}} \right]^T}$ and
\[
\begin{aligned}
\mathbf{x}_{t-1}
 &= \bigl[F_{exc}(t-1),F_{exc}(t-2),\ldots,\\
 &\qquad F_{exc}(t-m),F_{exc}(t-m-1)\bigr]^T.
\end{aligned}
\]
\indent The solution target of (\ref{arequation}) is to obtain the coefficients vector ${{\bf{A}}_i},i = 1,2,...m + 1$ at time $t$, it can be obtained by minimizing the following multi-step long-range accumulation ahead error:
\begin{equation}
    \mathop {\min }\limits_{{a_1},{a_2},...,{a_{m + 1}}} {\sum\nolimits_{i = m + {N_p} + 1}^t {\sum\nolimits_{i = 1}^{{N_p}} {( {{F_{exc}}(t) - {{\hat F}_{exc}}(t| {t - i})} )}}^2}
\end{equation}
where $N_p$ is the forecasting horizon over the AR model. After the optimization training process, the AR-based model can predict the future $N_p$ steps wave excitation moments based on the historical $m+1$ past observation steps.

\subsection{Transformer}
\begin{figure}[t]
    \centering
    \includegraphics[width=0.7\linewidth]{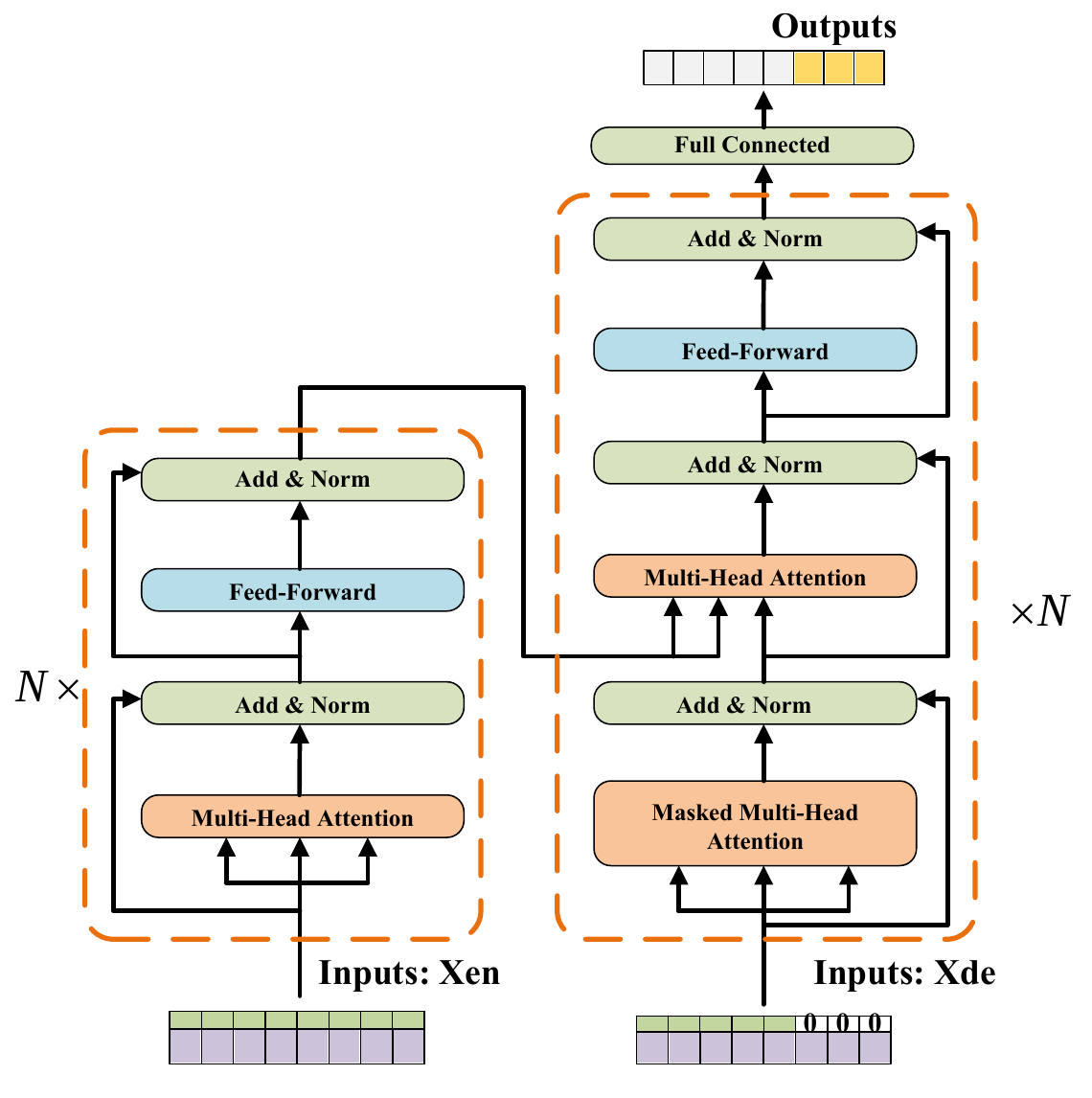}
    \caption{Typical structure of a Transformer.}
    \label{fig:Transformer}
\end{figure}

The Transformer is a novel encoder–decoder network architecture based on a self-attention mechanism \ref{fig:Transformer}. Although the Transformer was originally applied to sequence-to-sequence learning for language understanding, it has now been extensively applied in various fields, such as vision, speech, time series, and reinforcement learning. Due to the superiority of its self-attention mechanism, the Transformer has demonstrated powerful modeling capabilities for capturing correlations and interactions in time-series data.

In the case of time-series forecasting, the general structure of the Transformer is shown in Fig. 6. The encoder receives the input of the time series (i.e., $X_{\text{en}}$), and the input of the decoder comes from the partial sequence of $X_{\text{en}}$ and the placeholder padding of the forecast target elements. Furthermore, the inputs of the encoder and decoder embed the position encoding information of the time series as well as some covariates (e.g., timestamp information). The output of the decoder is the target value of the forecast element.
\section{Methodology}
\label{sec3}
\subsection{Wave excitation moment forecasting}
\begin{figure}[!htbp]
\centering
\includegraphics[width=\linewidth]{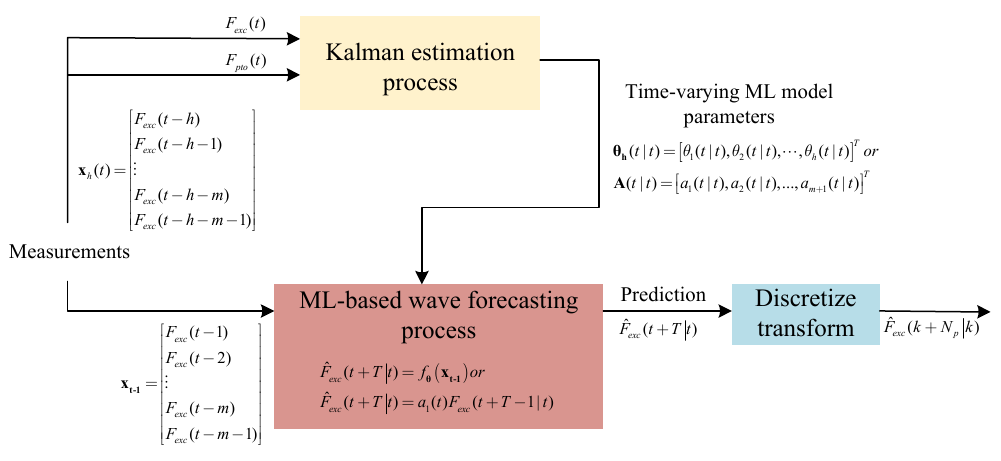}
\caption{Synoptic illustration of ML-based wave excitation moment forecasting problem.}
\label{fig:problem}
\end{figure}

The main task in wave excitation moment is to predict multiple receding horizon based on it historical observation. As given in Figure \ref{fig:problem}, the input is historical wave excitation moment sequences, which is represented as:
\begin{equation}
    {{\bf{x}}_h}(t) = \left[ \begin{array}{l}
{F_{exc}}(t - h)\\
{F_{exc}}(t - h - 1)\\
 \vdots \\
{F_{exc}}(t - h - m)\\
{F_{exc}}(t - h - m - 1)
\end{array} \right]
\end{equation}
and its PTO wave excitation moment denoted as ${F_{exc}}(t)$. The ML-based prediction model can be given by:
\begin{equation}
\begin{array}{l}
{{\hat F}_{exc}}(t + T\left| t \right.) = {f_{\bf{\theta }}}\left( {{{\bf{x}}_{{\bf{t - 1}}}}} \right)or\\
{{\hat F}_{exc}}(t + T\left| t \right.) = {\bf{A}}(t|t){{\bf{x}}_{{\bf{t - 1}}}}^T
\end{array}
\end{equation}
where $\bf{\theta}$ is the hyper-parameters, ${\bf{A}}$ is the coefficient with historical approximation and $f$ is the nonlinear mapping function.

\begin{figure*}[!htbp]
\centering
\includegraphics[width=\linewidth]{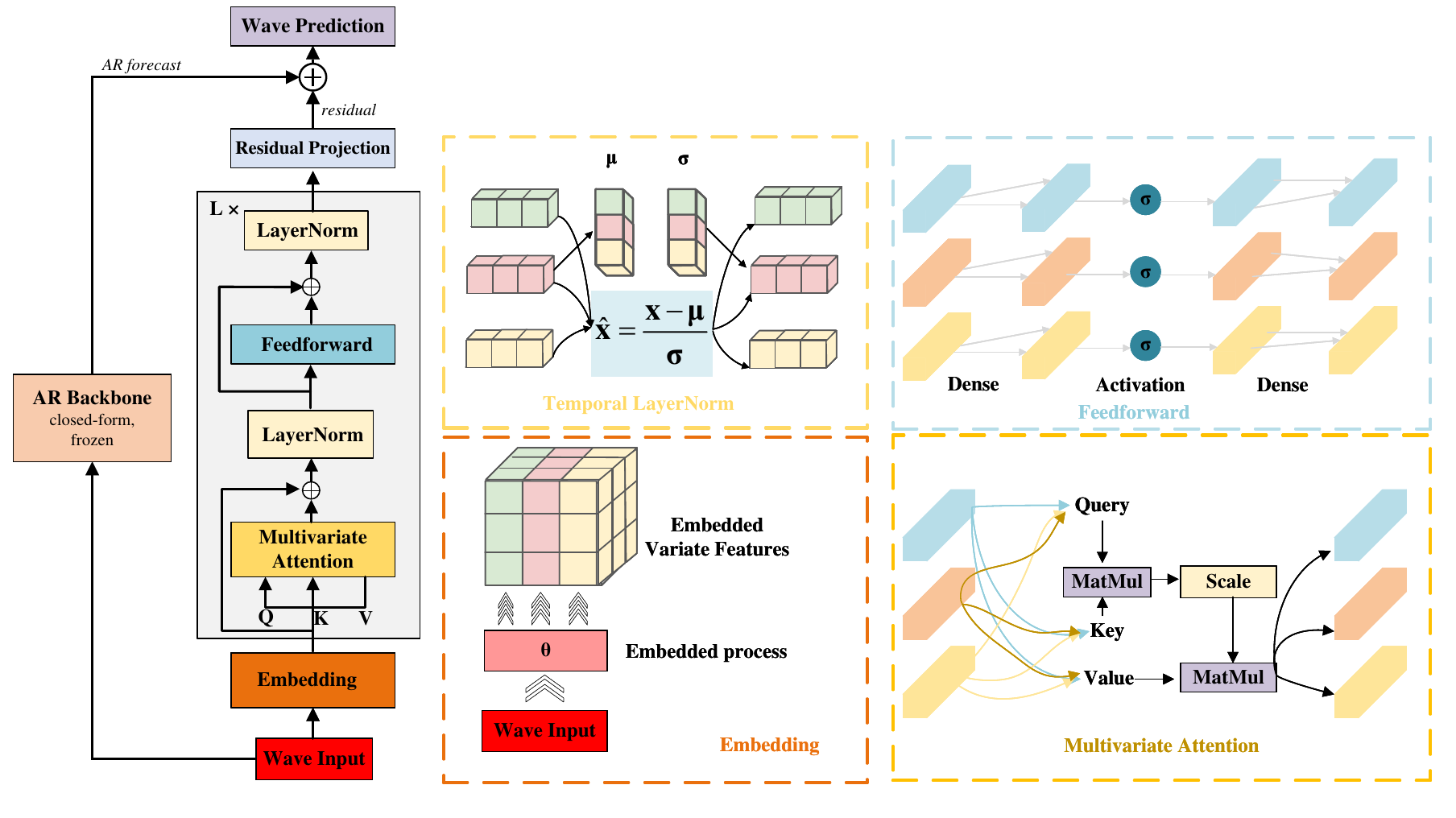}
\caption{The framework of the proposed StableFormer.}
\label{fig:1}
\end{figure*}
\subsection{Proposed StableFormer prediction}
We denote the entities of a multivariate time series by $x_{i, t}^{0} \in$ $\mathbb{R}$ for $i \in\{1, \ldots, D\}$ where $t$ is the time index. Thus the multivariate vector at time $t$ is given by $\mathbf{x}_{t}^{0} \in \mathbb{R}^{D}$. It is a data-driven regressive model shown in Figure \ref{fig:1}.

\begin{algorithm2e}[h]
\caption{StableFormer: overall architecture for wave forecasting}
\label{alg:StableFormer}
\KwIn{Input historical lookback wave observations ${\bf{X}} \in \mathbb{R}^{T \times N}$; input length $T$; prediction length $N_p$; token dimension $D$; StableFormer block number $L$}
$X \gets X^\top$ \tcp{$X \in \mathbb{R}^{N \times T}$}
$H_0 \gets \text{MLP}(X)$ \tcp{$H_0 \in \mathbb{R}^{N \times D}$}
\For{$l \gets 1$ \KwTo $L$}{
    \tcp{Self-attention layer is applied on variate tokens.}
    $H_{l-1} \gets \text{LayerNorm}(H_{l-1} + \text{Self-Attn}(H_{l-1}))$ \tcp{$H_{l-1} \in \mathbb{R}^{N \times D}$}
    \tcp{Feed-forward network is utilized for series representations, broadcasting to each token.}
    $H_l \gets \text{LayerNorm}(H_{l-1} + \text{Feed-Forward}(H_{l-1}))$ \tcp{$H_l \in \mathbb{R}^{N \times D}$}
}
$\hat{F}_{exc} \gets \text{MLP}(H_L)$ \tcp{Project tokens back to predicted series, $\hat{F}_{exc} \in \mathbb{R}^{N \times N_p}$}
$\hat{F}_{exc} \gets \hat{F}_{exc}^\top$ \tcp{$\hat{F}_{exc} \in \mathbb{R}^{N_p \times N}$}
\Return{$\hat{F}_{exc}$} \tcp{Return the wave forecasting result}
\end{algorithm2e}

Algorithm 1 outlines the training procedure for each time step within the prediction window using this objective function. \\
\section{StableFormer for wave forecasting}
\label{Sec4}
In the realm of multivariate time series forecasting, we consider historical wave observations represented as \(\mathbf{X}=\{\mathbf{x}_{1}, \ldots, \mathbf{x}_{T}\} \in \mathbb{R}^{T \times N}\), where \(T\) denotes the number of time steps and \(N\) represents the number of variates. Our objective is to predict future wave excitation observations over \(N_p\) time steps, denoted as \(\mathbf{F}_{exc}=\{\mathbf{x}_{T+1}, \ldots, \mathbf{x}_{T+N_p}\} \in \mathbb{R}^{N_p \times N}\). For clarity, we denote \(\mathbf{X}_{t,:}\) as the recorded values at time step \(t\), and \(\mathbf{X}_{i, n}\) as the complete time series corresponding to variate \(n\). It is essential to note that \(\mathbf{X}_{t,:}\) may not encompass all time points that reflect the same underlying event due to systematic time lags among the variates in the dataset. Moreover, the elements of \(\mathbf{X}_{t,:}\) can vary significantly in their physical measurements and statistical distributions, a characteristic often shared by the variate \(\mathbf{X}_{i, n}\).

\subsection{Overview of the Structure}

The proposed StableFormer, depicted in Figure 4, utilizes an encoder-only architecture derived from the Transformer framework, comprising embedding, projection, and Transformer blocks.

Instead of treating multiple variates at a given time as a single token, as commonly done in Transformer-based forecasting models, we have identified that this approach may not effectively facilitate learning meaningful attention maps. This insight is supported by the growing adoption of Patching techniques that expand the application scope of Transformers. Additionally, the success of linear forecasting models raises questions about the necessity of utilizing a complex encoder-decoder structure for token generation. Consequently, our StableFormer adopts an encoder-only paradigm that emphasizes representation learning and adaptive correlation among multivariate time series. Each time series, influenced by underlying complex processes, is tokenized to capture the properties of its respective variate. Self-attention mechanisms then enable mutual interactions, followed by independent processing through feed-forward networks to extract series representations. Notably, the task of generating predicted series is delegated to linear layers, which previous studies have demonstrated to be highly effective; we provide a detailed analysis of this in the following section.

Given these considerations, the prediction of future series for each specific variate \(\hat{\mathbf{F}_{exc}}_{:, n}\) based on the historical series \(\mathbf{X}_{:, n}\) is mathematically formulated as follows:

\begin{align}
\mathbf{h}_{n}^{0} &= \operatorname{Embedding}(\mathbf{X}_{:, n}), \\
\mathbf{H}^{l+1} &= \operatorname{TrmBlock}(\mathbf{H}^{l}), \quad l=0, \ldots, L-1, \tag{1} \\
\hat{\mathbf{F}_{exc}}_{:, n} &= \operatorname{Projection}(\mathbf{h}_{n}^{L}),
\end{align}

where \(\mathbf{H}=\{\mathbf{h}_{1}, \ldots, \mathbf{h}_{N}\} \in \mathbb{R}^{N \times D}\) contains \(N\) embedded tokens, each of dimension \(D\), and the superscript indicates the layer index. The embedding function \(\mathbb{R}^{T} \to \mathbb{R}^{D}\) and the projection function \(\mathbb{R}^{D} \to \mathbb{R}^{N_p}\) are both realized using multi-layer perceptrons (MLPs). The resulting variate tokens undergo self-attention, enabling mutual interaction, while each token is processed independently through the shared feed-forward network within each Transformer block. Notably, since the sequential order is inherently captured through neuron permutations in the feed-forward network, positional embeddings, which are typically utilized in standard Transformers (vanilla Transformer), are unnecessary in our architecture.

The StableFormer architecture fundamentally imposes no stringent requirements beyond the applicability of attention for multivariate correlation. This flexibility permits the integration of various efficient attention mechanisms, thereby reducing computational complexity as the number of variates increases. Furthermore, the adaptable nature of attention allows the model to accommodate varying token counts from training to inference, enabling training on arbitrary numbers of variates. The performance of the inverted StableFormer has been thoroughly evaluated in experiments related to wave excitation moments, demonstrating its superiority in time series forecasting tasks.

\subsection{Components of StableFormer}

The architecture consists of a stack of \(L\) blocks, each containing layer normalization, feed-forward networks, and self-attention modules. The roles of these components in the inverted architecture are reexamined with precision.

\textbf{Layer Normalization:} Originally introduced to enhance the convergence and stability of deep networks, layer normalization in conventional Transformer-based forecasters normalizes the multivariate representations corresponding to the same timestamp, facilitating the fusion of variates. However, when the collected time points do not represent identical events, this normalization can introduce noise through interactions among non-causal or delayed processes. In our inverted version, normalization is applied to the series representation of each individual variate. This approach has been empirically validated to effectively address non-stationary issues. Furthermore, since all series are treated as variate tokens and normalized to a Gaussian distribution, discrepancies arising from inconsistent measurements are mitigated. In contrast, traditional architectures normalize distinct tokens of time steps, potentially leading to overly smoothed time series.

\begin{equation}
\operatorname{LayerNorm}(\mathbf{H})=\left\{\left.\frac{\mathbf{h}_{n}-\operatorname{Mean}(\mathbf{h}_{n})}{\sqrt{\operatorname{Var}(\mathbf{h}_{n})}} \right|\, n=1, \ldots, N\right\} \tag{2}
\end{equation}

\textbf{Feed-Forward Network:} In the proposed StableFormer architecture, the feed-forward network (FFN) serves as a fundamental component for encoding token representations, applied uniformly across each token. However, the conventional approach, wherein multiple variates of the same timestamp collectively form a token, may be inadequate for extracting sufficient predictive information. In our inverted design, the FFN is leveraged on the series representation of each variate token. According to the universal approximation theorem, FFNs can extract complex representations to characterize time series. By stacking these inverted blocks, we aim to encode the observed time series and decode the representations to predict future series through dense non-linear connections, effectively functioning as recent models built entirely on MLPs.

Interestingly, the uniform linear operations applied to independent time series reflect a synergy between contemporary linear forecasters and Channel Independence, enhancing our understanding of series representations. Recent analyses of linear forecasters indicate that temporal features extracted by MLPs should be shared among distinct time series. We offer a compelling explanation: the neurons in the MLP are trained to capture intrinsic properties of any time series, such as amplitude, periodicity, and frequency spectrums (viewing neurons as filters). This approach may yield a more advantageous predictive representation than self-attention mechanisms applied at individual time points. Experimental validations illustrate that this division of labor capitalizes on the benefits of linear layers, notably improving performance when provided with extended lookback series and enhancing generalization across unseen variates.

\textbf{Self-Attention:} Although the attention mechanism is traditionally employed to facilitate modeling of temporal dependencies in prior forecasting models, our inverted architecture treats the entire series of each variate as an independent process. Specifically, with the comprehensive representations of each time series represented as \(\mathbf{H}=\{\mathbf{h}_{0}, \ldots, \mathbf{h}_{N}\} \in \mathbb{R}^{N \times D}\), the self-attention module generates linear projections to derive queries, keys, and values \(\mathbf{Q}, \mathbf{K}, \mathbf{V} \in \mathbb{R}^{N \times d_{k}}\), where \(d_{k}\) signifies the projected dimension.

Letting \(\mathbf{q}_{i}, \mathbf{k}_{j} \in \mathbb{R}^{d_{k}}\) represent the specific query and key for a given (variate) token, we observe that each entry of the pre-Softmax scores is computed as \(\mathbf{A}_{i, j}=\left(\mathbf{Q} \mathbf{K}^{\top} / \sqrt{d_{k}}\right)_{i, j} \propto \mathbf{q}_{i} \cdot \mathbf{k}_{j}\). Following the application of the softmax function, the attention scores \(\mathbf{A}\) are multiplied by \(\mathbf{V}\) to produce the final representations:

\begin{equation}
\mathbf{Z}_{i}=\sum_{j=1}^{N} \mathbf{A}_{i, j} \mathbf{v}_{j} \tag{3}
\end{equation}

Thus, the self-attention mechanism facilitates the capture of temporal correlations among the \(N\) variate representations, condensing them into a single representation for each variate, which is subsequently processed through the feed-forward networks.

Overall, the components of StableFormer provide a flexible architecture, allowing for the tuning of self-attention and feed-forward network configurations according to reasonable design requirements.

\section{Results}
\label{sec4}
In this section, we utilize StableFormer for wave excitation moment forecasting. Some other state-of-the-art prediction method is used as a competitive. We compare the proposed algorithm with long-short time memory, gated recurrent network, recurrent neural network, and auto-aggressive model. To make the competitive comparison for the state-of-the-art algorithms, we tested our proposed algorithms under the regular and irregular wave conditions, each kind of wave condition has 6 group cases (see Table \ref{tab:waveparameters}). The 1:20 Wavestar model is used as an evaluation of the proposed Stableformer. Table \ref{tab:modelparameter} specifies all the model parameters.

\begin{table}[t]\small
\caption{Model parameters for the scale model of the Wavestar device}
\label{tab:modelparameter}
\begin{tabular}{lll}
\hline
\multicolumn{3}{c}{Hydrodynamic   parameters}                                                                                                                                                                                                                                                                            \\ \hline
Inertia of arm and float                                                                                                                                            & $J$                                                                     & 1.04 $kg m^2$                                                                \\
Added inertia                                                                                                                                                       & ${J_\infty }$                                                           & 0.4805 $kg m^2$                                                             \\
Hydrostatic stiffness coefficient                                                                                                                                   & ${K_{hs}}$                                                              & 92.33 $Nmrad^{-1}$                                                             \\
Rotational linear damping                                                                                                                                           & ${b_v}$                                                                 & 1.80 $Nmrad^{-1}s^{-1}$                                                           \\ \hline
\multicolumn{3}{c}{Radiation   moment impulse response realisation}                                                                                                                                                                                                                                                      \\ \hline
\begin{tabular}[c]{@{}l@{}}${A_r}   =  \begin{bmatrix}
    { - 13.59}&{ - 13.35}\\    {8.00}&{0.00}\\
\end{bmatrix}$\end{tabular} & \multicolumn{2}{l}{\begin{tabular}[c]{@{}l@{}}${B_r} = \begin{bmatrix}
     8.0\\      0.0\\
\end{bmatrix}$\end{tabular}} \\
\begin{tabular}[c]{@{}l@{}}${C_r} =  \begin{bmatrix}
     {4.739}&{0.5}\\
\end{bmatrix}$\end{tabular}   & \multicolumn{2}{l}{${D_r} =  - 0.1586$}                                                                                                            \\ \hline
\end{tabular}
\end{table}

\begin{table}[!htbp]\small
\caption{Parameters for wave generation using JONSWAP spectrum. Significant wave height $H_m$, peak period $T_p$ and peak enhancement factor $\gamma $}
\centering
\label{tab:waveparameters}
\begin{tabular}{lllll}
\hline
\multirow{2}{*}{Categories} & $H_m$      & $T_p$      & $\gamma $ & Duration \\
                      & {[}m{]} & {[}s{]} & {[}-{]}   & {[}s{]}  \\
                      \hline
Case \#1                   & 0.0208  & 0.988   & 1.0       & 98.8     \\
Case \#2                   & 0.0625  & 1.412   & 1.0       & 141.2    \\
Case \#3                   & 0.1042  & 1.836   & 1.0       & 183.6    \\
Case \#4                   & 0.0208  & 0.988   & 3.3       & 98.8     \\
Case \#5                   & 0.0625  & 1.412   & 3.3       & 141.2    \\
Case \#6                   & 0.1042  & 1.836   & 3.3       & 183.6    \\
\hline
\end{tabular}
\end{table}

\begin{figure}[!htbp]
\centering
\includegraphics[width=\linewidth]{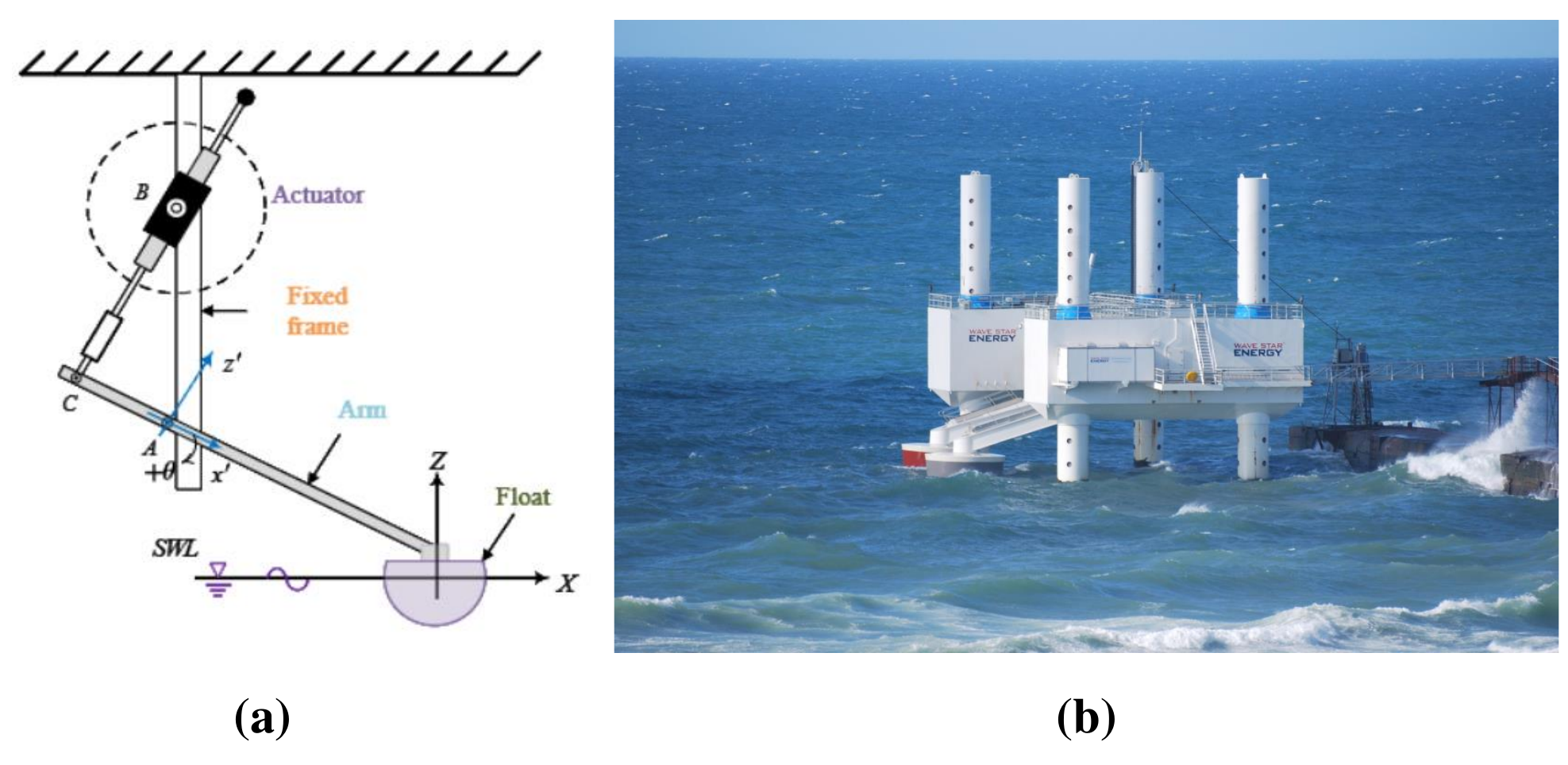}
\caption{The 1:20 scale laboratory representing the Wavestar prototype WEC. (a) sketch of the device with hydrodynamic and structural loads; (b) Wavestar prototype at Hanstholm (Denmark, photo by Francesco Ferri, from WaveStar website.).}
\label{fig:9}
\end{figure}

\begin{figure}[!htbp]
\centering
\includegraphics[width=0.4\textwidth]{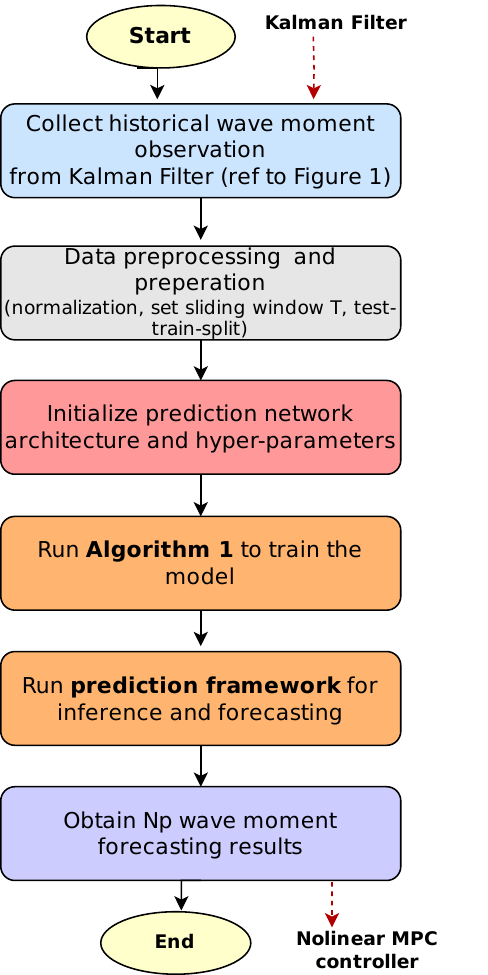}
\caption{The full-scale framework for the prediction and control.}
\label{fig:10}
\end{figure}

\subsection{Turbulent waves forecasting}
In this part, we test our proposed algorithms under the irregular wave condition. The experimental details are similar with \cite{lei2024wave}.
\begin{figure}[!htbp]
    \centering
    \includegraphics[width=0.8\linewidth]{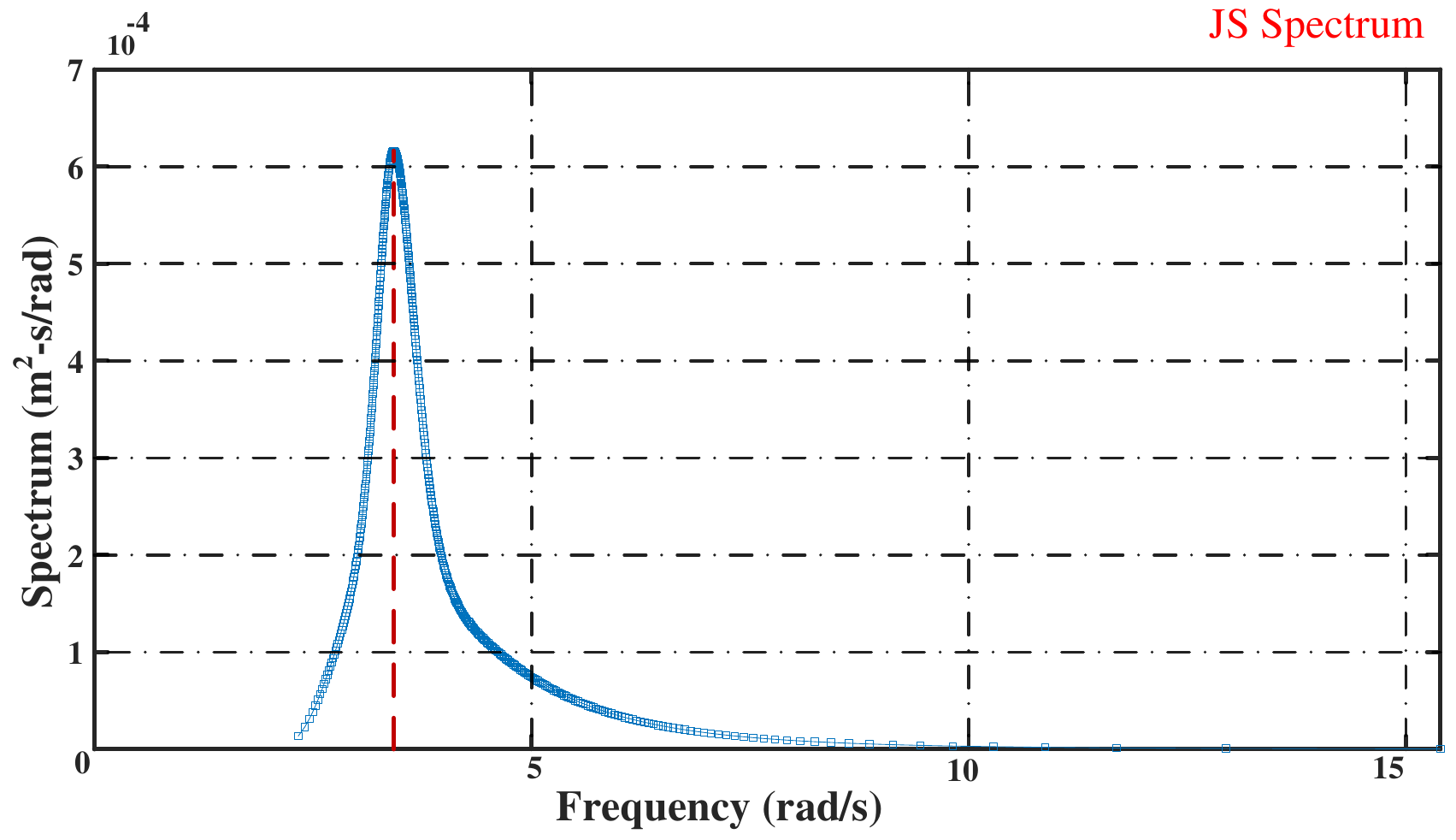}
    \caption{JAWSWAP spectrum.}
    \label{fig:JS_Spectrum}
\end{figure}
this experimental setting is consistent with, and has been reported in, prior studies \cite{nguyen2018short,nguyen2016experimental,zurkinden2014non,shi2019wave} and is summarized here for completeness.
\subsection{Results and performance analysis}
\subsubsection{Short-term forecasting}
In the control-oriented wave prediction tasks, the downstream wave excitation moment prediction horizons, $N_p$, for Cases 1 through 6 are set to 20, 30, 40, 20, 30, and 40, respectively. The sampling frequency is 20 Hz, meaning that in the WEC-Sim numerical simulations, prediction times of 1, 1.5, and 2 seconds are sufficient for the nonlinear model predictive control stage. This explains why most previous studies have focused on short-term forecasting. In fact, while longer prediction horizons increase computational cost, they can offer more accurate predictions that are valuable for optimal control inputs. Therefore, we first examine the short-term performance of various forecasting methods.

\begin{table*}[ht]\small
\caption{The short-term performance for the different wave excitation prediction under the different wave cases.}
\label{tab:short-term}
\centering
\begin{tabular}{lllllllll}
\hline
\multirow{1}{*}{Methods} & Index & Case \#1      & Case \#2      & Case \#3 & Case \#4 & Case \#5 & Case \#6\\
\hline
\multirow{2}{*}{MLP}       & $MSE$   & 1.0070  & 0.9834   & 0.9729   & 0.9836  & 0.9682   & 0.9706 \\
                          & $RMSE$  & 1.0034  & 0.9916   & 0.9863   & 0.9917  & 0.9839   & 0.9851 \\
\multirow{2}{*}{LSTM}     & $MSE$   & 0.2125  & 0.1638   & 0.1162   & 0.1926  & 0.2238   & 0.0798 \\
                          & $RMSE$  & 0.4069  & 0.4047   & 0.3408   & 0.4388  & 0.4730   & 0.2824\\
\multirow{2}{*}{TCN}     & $MSE$   & 0.9584  & 0.8857   & 0.7685   & 0.8425  & 0.7891   & 0.6852 \\
                          & $RMSE$  & 0.9789  & 0.9411   & 0.8766   & 0.9178  & 0.8883   & 0.8277\\
\multirow{2}{*}{RNN}     & $MSE$   & 0.7112  & 0.6504   & 0.5536   & 0.5524  & 0.5271   & 0.4029 \\
                          & $RMSE$  & 0.8433  & 0.8064   & 0.7440   & 0.7432  & 0.7260   & 0.6347\\
\multirow{2}{*}{Transformer}     & $MSE$   & \textbf{0.2670}  & 0.1660   & 0.0150   & 0.2331  & 0.1967   & \textbf{0.1393} \\
                                 & $RMSE$  & 0.5167  & 0.4074   & 0.3240   & 0.4828  & 0.4435   & 0.3732\\
\multirow{2}{*}{GRU}      & $MSE$   & 0.3616  & 0.2441   & 0.2678   & 0.3186  & 0.3489   & 0.3335 \\
                          & $RMSE$  & 0.6013  & 0.4940   & 0.5174   & 0.5644  & 0.5906   & 0.5774\\
\multirow{2}{*}{DeepAR}     & $MSE$   & 0.9006  & 0.7290   & 0.7291   & 0.9363  & 0.7433   & 0.6685 \\
                          & $RMSE$  & 0.9489  & 0.8538   & 0.8538   & 0.9676  & 0.8621   & 0.8176\\
\multirow{2}{*}{\textbf{StableFormer}}     & $MSE$   & \textbf{0.3730}  & \textbf{0.2651}   & \textbf{0.1672}   & \textbf{0.3698}  & \textbf{0.1842}   & \textbf{0.2006} \\
                          & $RMSE$  & 0.6107  & 0.5149   & 0.4089   & 0.6081  & 0.4315   & 0.4478\\
\hline
\end{tabular}
\end{table*}

\begin{figure*}[t]
     \centering
     \begin{subfigure}[t]{0.3\textwidth}
         \centering
         \includegraphics[width=\textwidth]{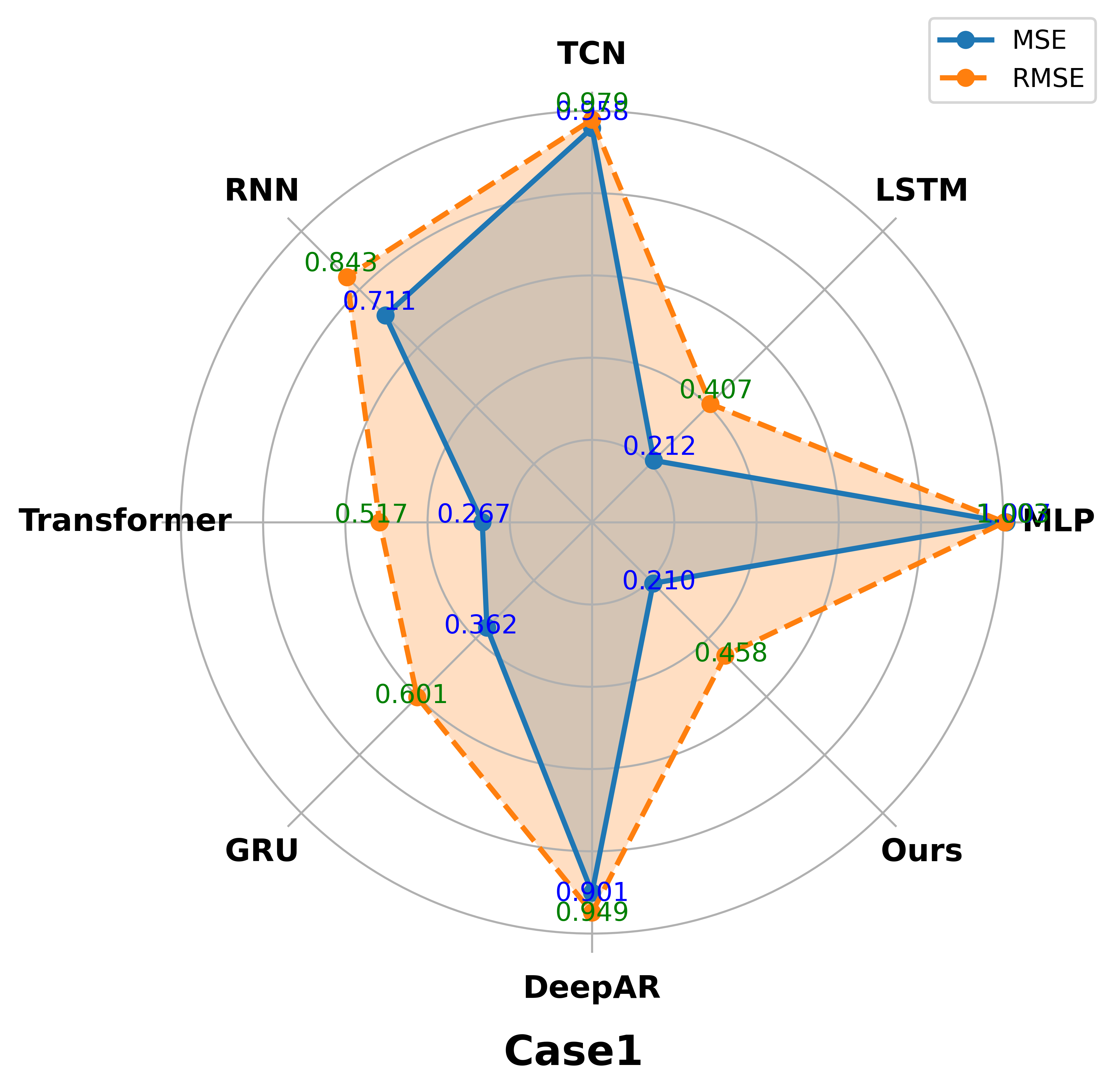}
         \caption{}
         \label{fig:mse-ss1}
     \end{subfigure}
     \begin{subfigure}[t]{0.3\textwidth}
         \centering
         \includegraphics[width=\textwidth]{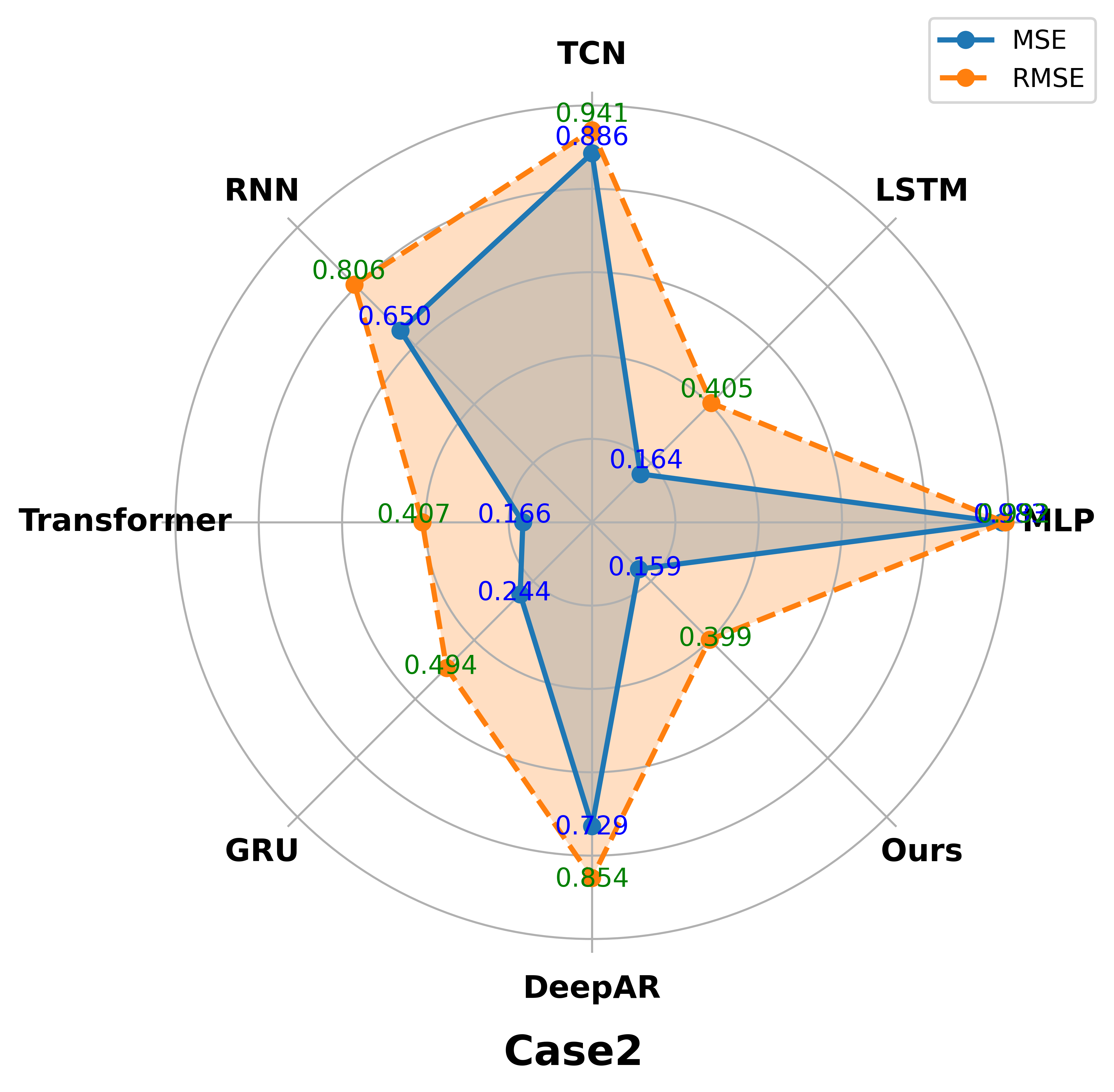}
         \caption{}
         \label{fig:mse-ss2}
     \end{subfigure}
     \begin{subfigure}[t]{0.3\textwidth}
         \centering
         \includegraphics[width=\textwidth]{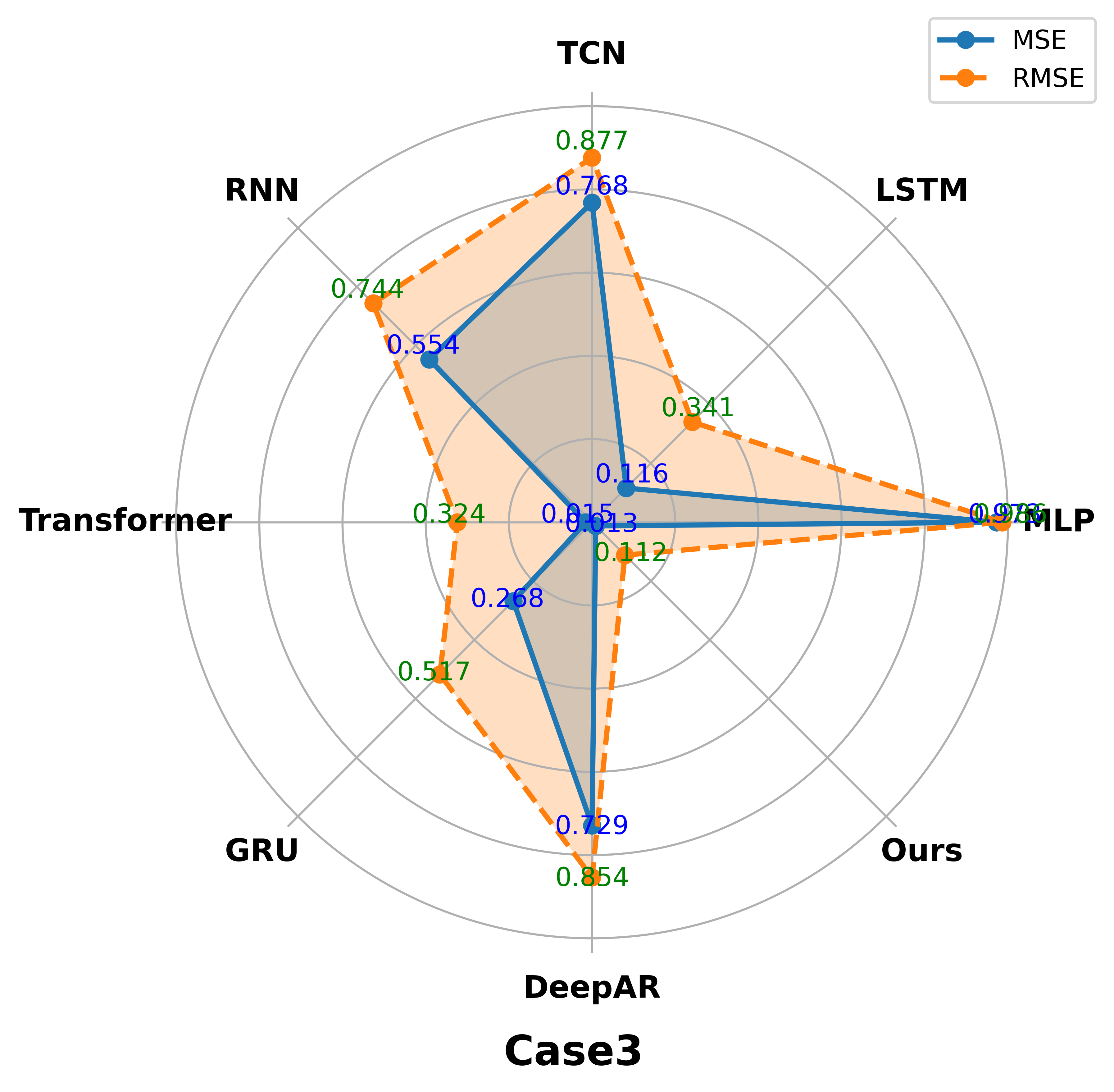}
         \caption{}
         \label{fig:mse-ss3}
     \end{subfigure}
     \begin{subfigure}[t]{0.3\textwidth}
         \centering
         \includegraphics[width=\textwidth]{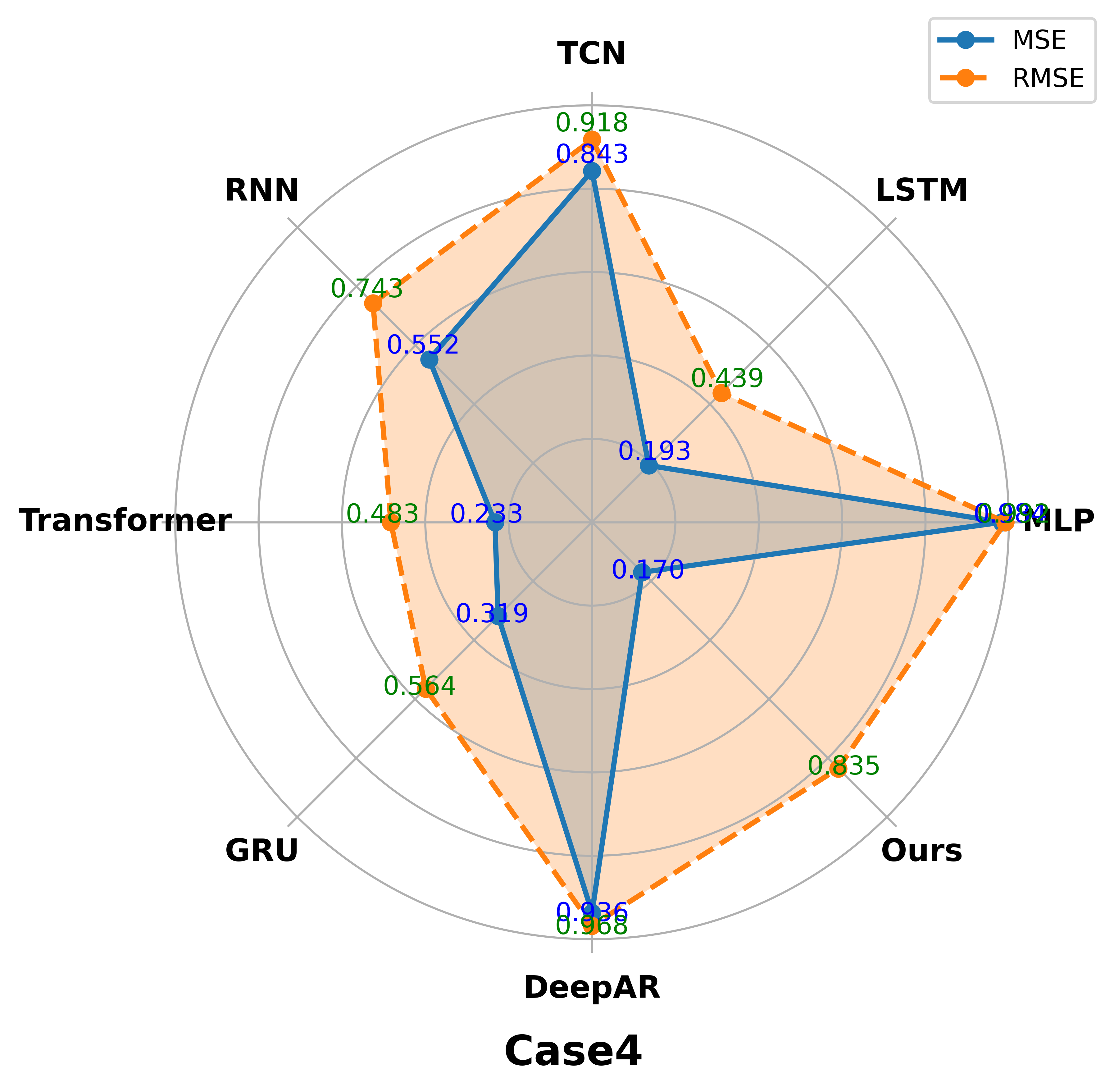}
         \caption{}
         \label{fig:mse-ss4}
     \end{subfigure}
     \begin{subfigure}[t]{0.3\textwidth}
         \centering
         \includegraphics[width=\textwidth]{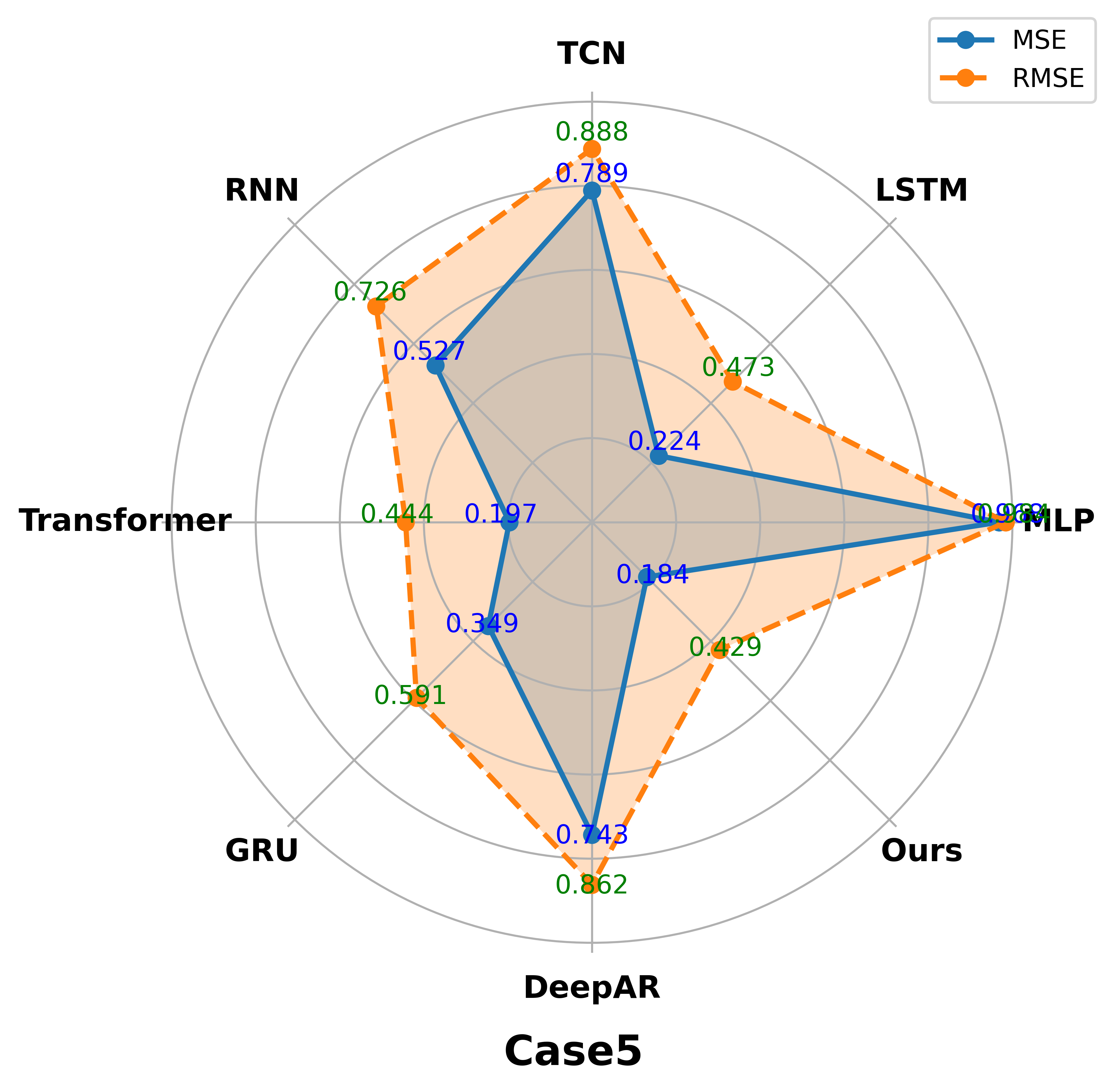}
         \caption{}
         \label{fig:mse-ss5}
     \end{subfigure}
     \begin{subfigure}[t]{0.3\textwidth}
         \centering
         \includegraphics[width=\textwidth]{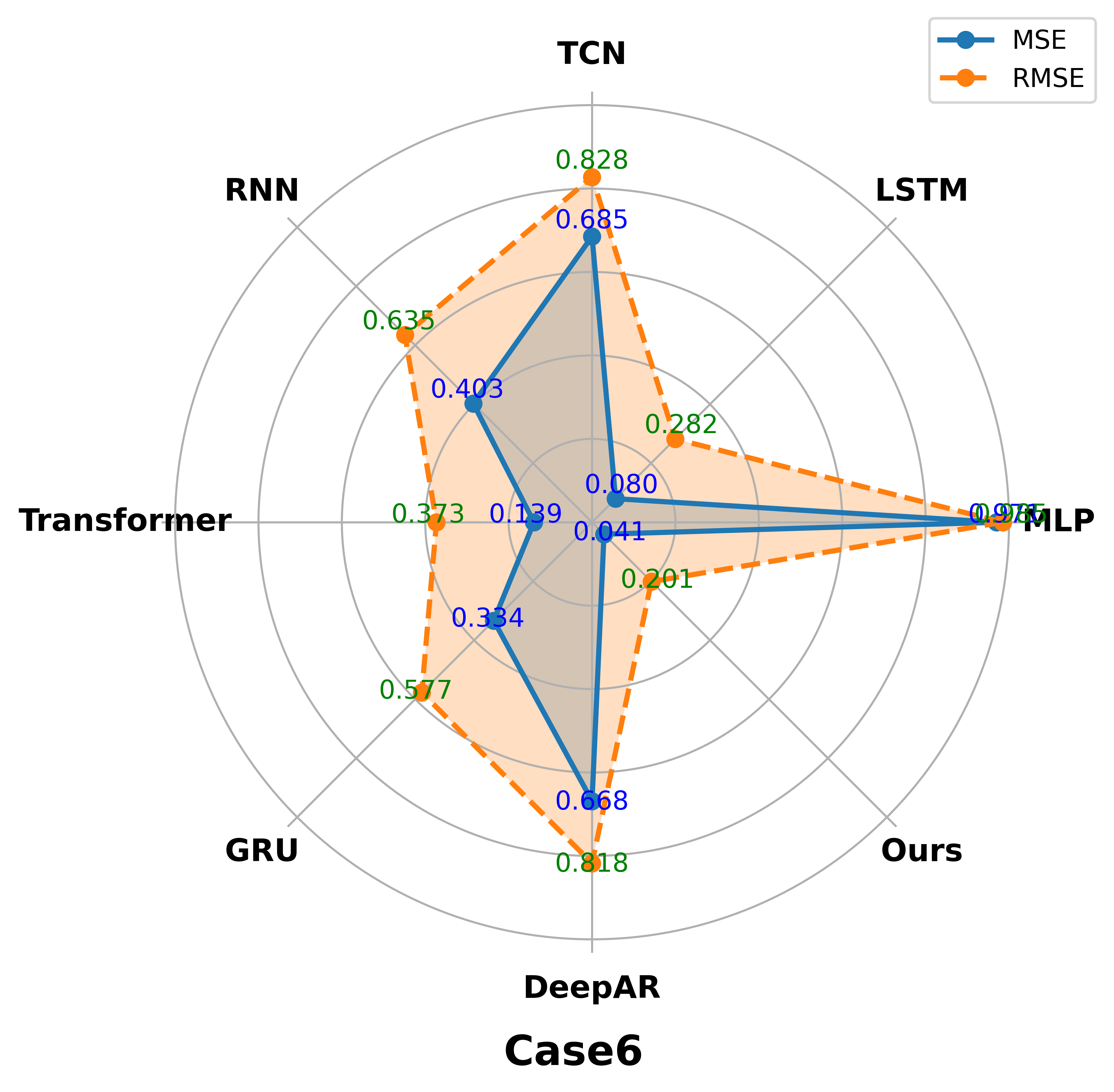}
         \caption{}
         \label{fig:mse-ss6}
     \end{subfigure}
        \caption{Short-term wave excitation moment prediction algorithms. (a)-(f) are the normalized wave excitation moment prediction under sea cases 1-6. }
        \label{fig:msecases}
\end{figure*}
The competitive algorithms such as LSTM, GRU, TCN, MLP, villa Transformer are compared in the simulation experiments.

Table \ref{tab:short-term}

\begin{table*}[t]\small
\caption{The long-term prediction for the different wave excitation prediction under the different wave cases.}
\label{tab:long-term}
\centering
\begin{tabular}{lllllllll}
\hline
\multirow{1}{*}{Methods} & Index & Case \#1      & Case \#2      & Case \#3 & Case \#4 & Case \#5 & Case \#6\\
\hline
\multirow{2}{*}{MLP}       & $MSE$   & 1.0585  & 1.0489   & 1.0694   & 1.0604  & 1.0930   & 1.1103 \\
                          & $RMSE$  & 1.0289  & 1.0241   & 1.0341   & 1.0298  & 1.0455   & 1.0537 \\
\multirow{2}{*}{LSTM}     & $MSE$   & 0.0062  & 0.0030   & 0.0019   & 0.0083  & 0.0668   & 0.0068 \\
                          & $RMSE$  & 0.0786  & 0.0546   & 0.0439   & 0.0913  & 0.0817   & 0.0828\\
\multirow{2}{*}{TCN}     & $MSE$   & 0.8677  & 0.8378   & 0.8544   & 0.9102  & 0.9407   & 0.9854 \\
                          & $RMSE$  & 0.9315  & 0.9153   & 0.9243   & 0.9540  & 0.9699   & 0.9927\\
\multirow{2}{*}{RNN}     & $MSE$   & 1.0425  & 0.8081   & 0.1088   & 0.4965  & 1.0699   & 1.0682 \\
                          & $RMSE$  & 1.0210  & 0.8990   & 0.3299   & 0.7046  & 1.0344   & 1.0336\\
\multirow{2}{*}{Transformer}     & $MSE$   & \textbf{0.1336}  & 0.3032   & 0.1826   & 0.1397  & 0.0754   & \textbf{0.0647} \\
                          & $RMSE$  & 0.3655  & 0.5506   & 0.4273   & 0.3738  & 0.2746   & 0.2543\\
\multirow{2}{*}{GRU}     & $MSE$   & 0.0032  & 0.0074   & 0.0050   & 0.0076  & 0.0032   & 0.0564 \\
                          & $RMSE$  & 0.0568  & 0.0858   & 0.0709   & 0.0869  & 0.0565   & 0.0720\\
\multirow{2}{*}{DeepAR}     & $MSE$   & 0.9006  & 0.7290   & 0.7291   & 0.9363  & 0.7433   & 0.6685 \\
                          & $RMSE$  & 0.9489  & 0.8538   & 0.8538   & 0.9676  & 0.8621   & 0.8176\\
\multirow{2}{*}{\textbf{StableFormer}}     & $MSE$   & 0.0224  & \textbf{0.0100}   & \textbf{0.0012}   & \textbf{0.0061}  & \textbf{0.0862}   & \textbf{0.0052} \\
                          & $RMSE$  & 0.1498  & 0.1000   & 0.0347   & 0.0783  & 0.2874   & 0.0720\\
\hline
\end{tabular}
\end{table*}

\subsubsection{Long-term forecasting}
In this part, we consider the long-term forecasting performance. We comprehensively compare the forecasting performance of the following models: Transformer, LSTM, GRU, TCN, MLP. The results are recorded with the official model configuration and the same batch size.

\begin{figure}[!htbp]
    \centering
    \includegraphics[width=\linewidth]{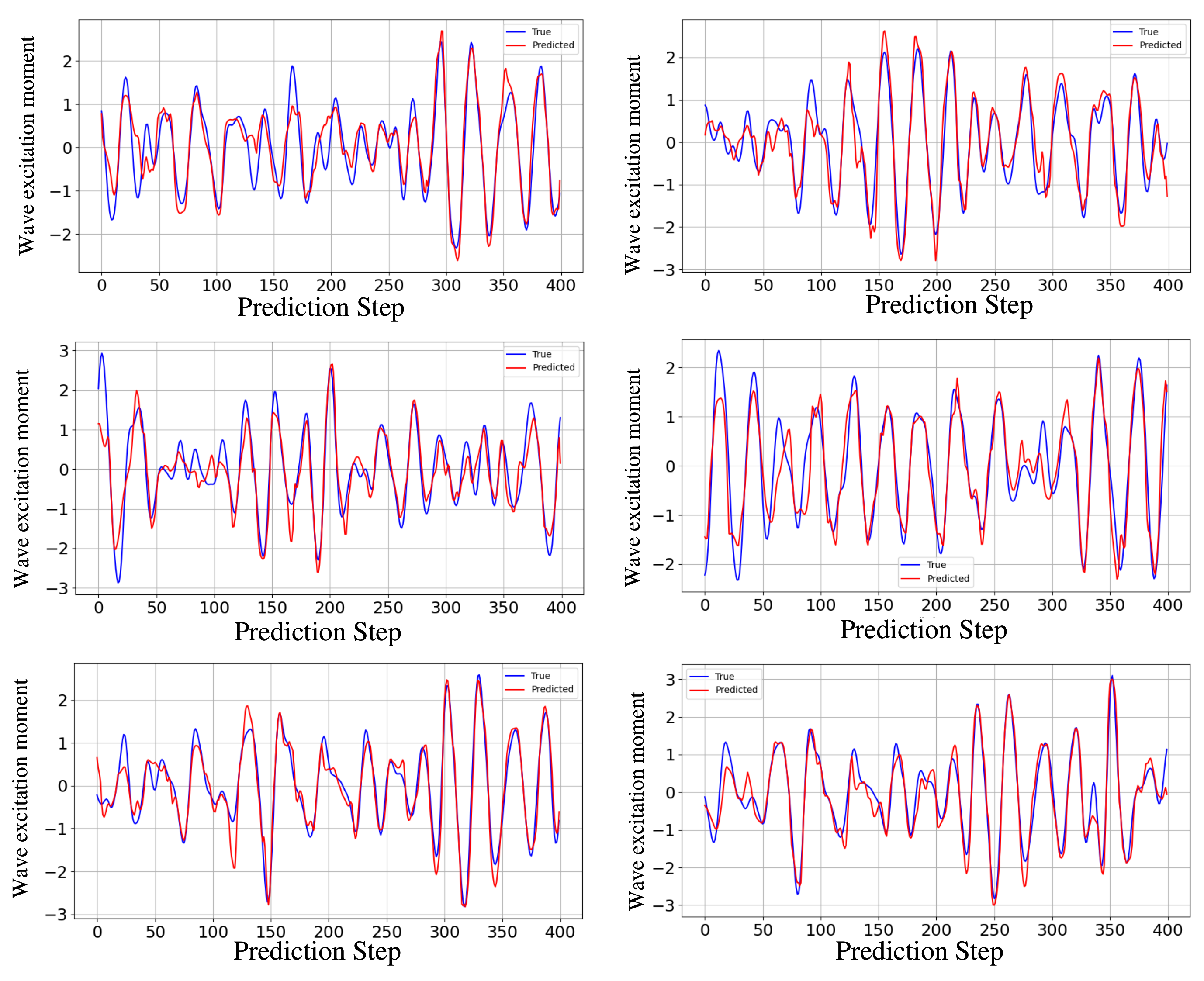}
    \caption{StableFormer forecasting performance with six different intervals under the SS1 case, the prediction step is 600, and the forecasting step is 400.}
    \label{fig:Transformer-ss1}
\end{figure}
\begin{figure}[!htbp]
    \centering
    \includegraphics[width=\linewidth]{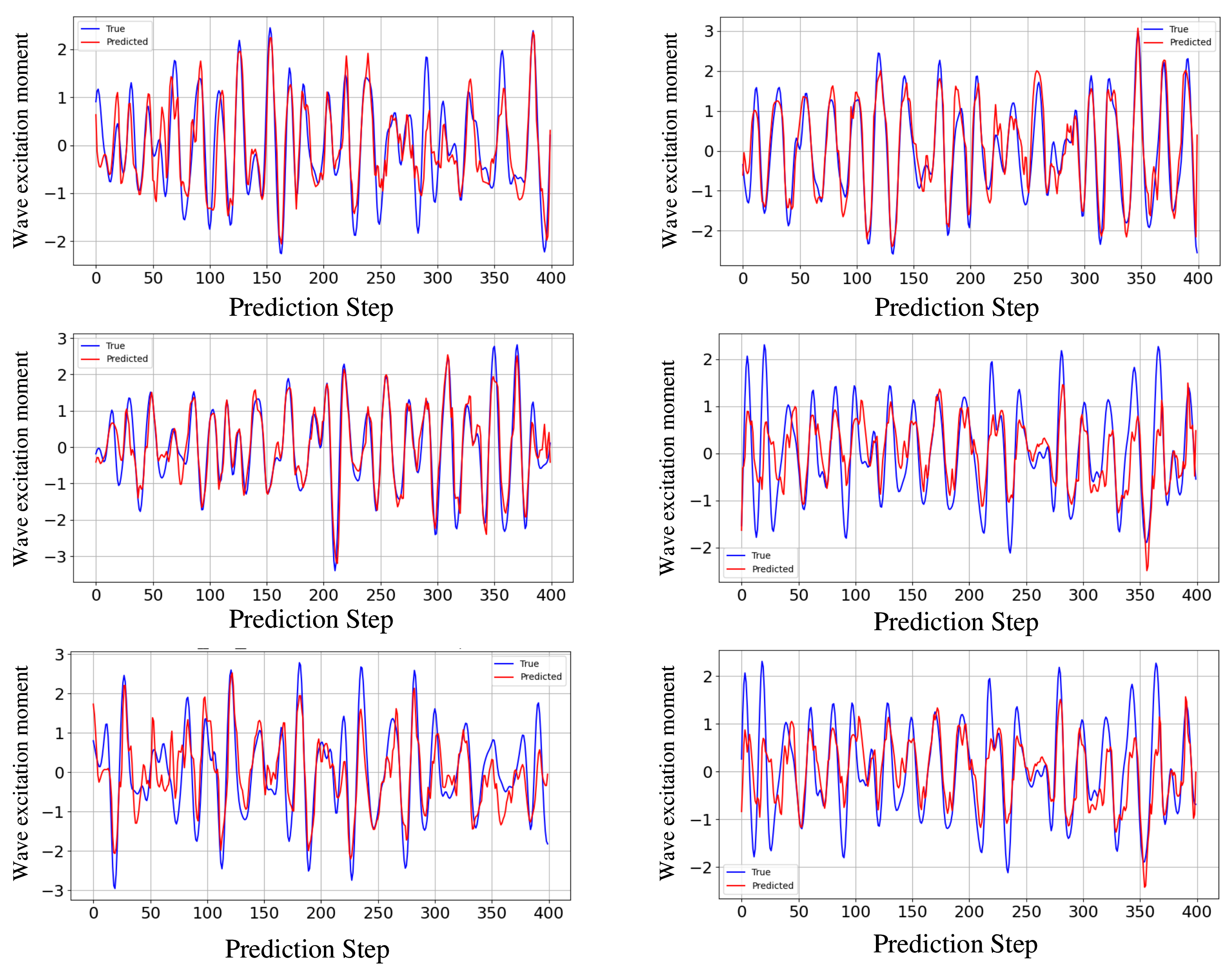}
    \caption{StableFormer forecasting performance with six different intervals under the SS2 case, the prediction step is 600, and the forecasting step is 400.}
    \label{fig:Transformer-ss2}
\end{figure}
\begin{figure}[t]
    \centering
    \includegraphics[width=\linewidth]{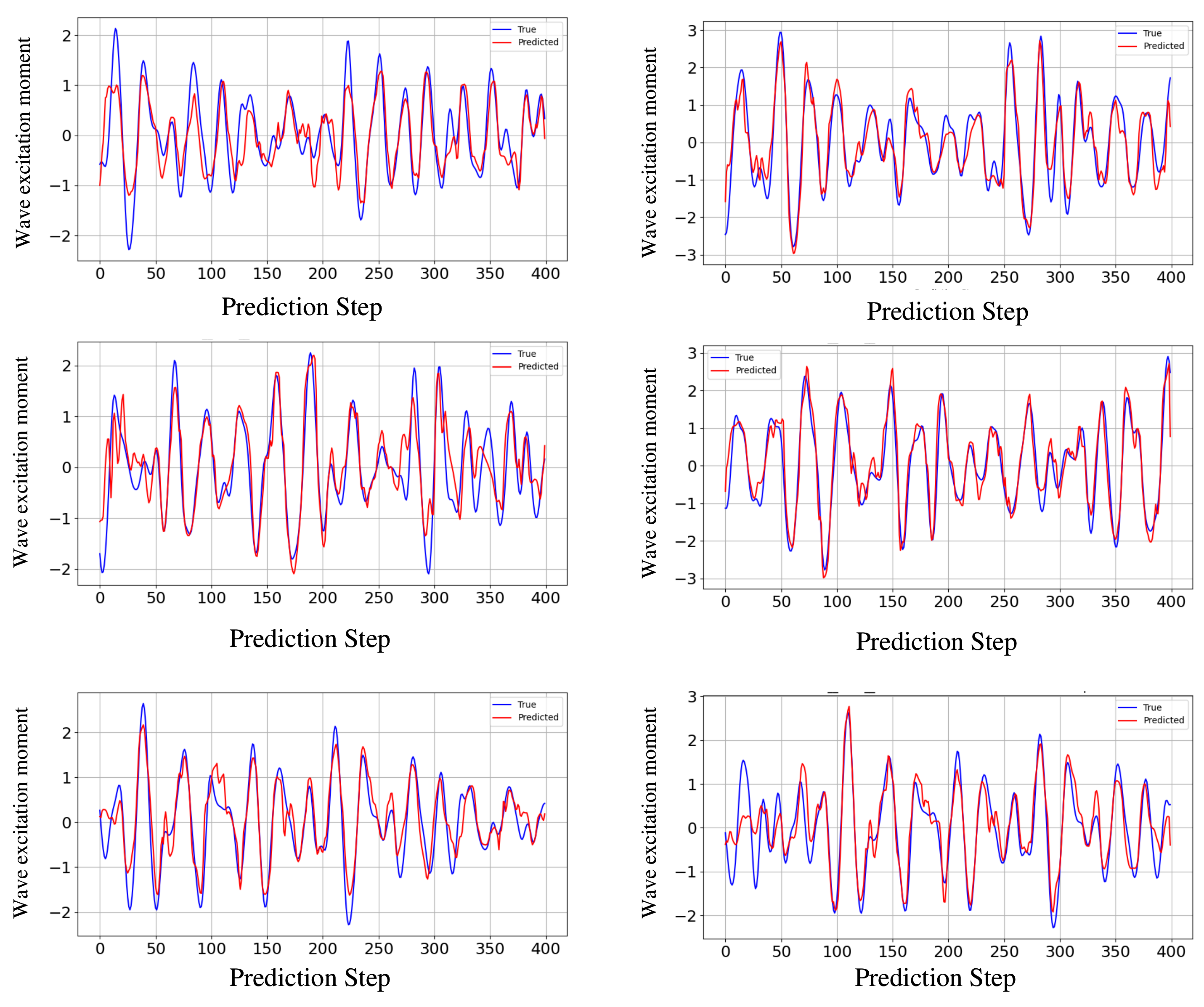}
    \caption{StableFormer forecasting performance with six different intervals under the SS3 case, the prediction step is 600, and the forecasting step is 400.}
    \label{fig:Transformer-ss3}
\end{figure}

\begin{figure}[!htbp]
    \centering
    \includegraphics[width=0.8\linewidth]{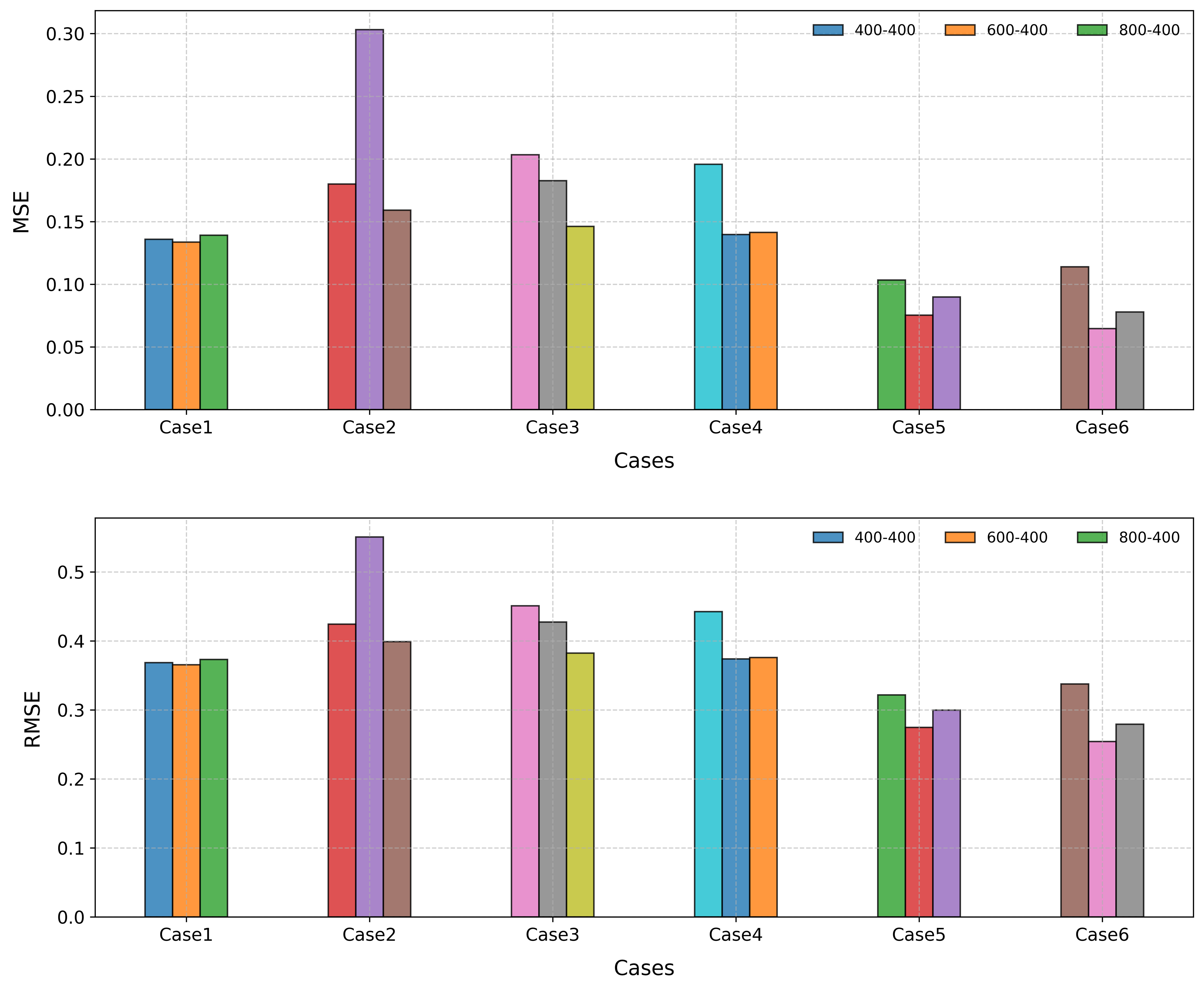}
    \caption{StableFormer long-term performance comparsion with different observation length.}
    \label{fig:tcn-lstm_ss6}
\end{figure}

\subsection{Hyper-parameter sensitivity and model efficiency}
We evaluate the hyperparameter sensitivity of StableFormer with respect to the following factors: the learning rate $\text{lr}$, the number of Transformer blocks $L$, and the hidden dimension $D$ of variate tokens. The historical observation length is set as 1x, 1.5x, and 2x times of prediction horizon, which means 40, 60, and 80 for short term, respectively. For exploring the longer-term performance boundary in our experimental design, we set the prediction horizon as 400, and then the corresponding historical observation length as 400, 600, 800. The results are reported in Figure 9.

The memory footprints are basically the same as other Transformers, but StableFormer can be trained faster. Based on the complexity of $O(N^2)$ of the attention module, where $N$ is the number of tokens, Transformer surpasses StableFormer in efficiency in this case because of $N = 600$ for the temporal token and $N = 800$ for the variate token.

Meanwhile, StableFormer achieves better performance on datasets with numerous variates, since the multivariate correlations can be explicitly utilized. By adopting a linear-complexity attention or the proposed efficient training strategy as mentioned in Figure 8 (trained on 20\% variates and forecast all variates), StableFormer can achieve a comparable speed and memory footprint with linear models. Moreover, the two strategies can be adopted together.

\section{Conclusion}
\label{sec5}
This paper proposes a novel wave forecasting algorithm based on a novel stable inverted transformer (StableFormer). The proposed method evaluates the practical short-term forecasting performance and explores the long-term forecasting performance. The paper also compares hyperparameter sensitivity with different historical observation length. The presented StableFormer has the stable and accurate wave excitation moment forecasting. It innovates the transformer's prediction performance and superior feature representation ability. For future consideration, we will focus on the study of robust control with integration of other renewable and sustainable energy, such as the wind energy. For instance, the large-scale semi-sphere wind turbine is deployed overseas, the performance is affected by the waves. Multi-source energy domains have a great benefits that awaiting us for further exploring.

\section*{Author contributions} Yongxiang Lei: Conceptualization, Data curation,Formal analysis, Software, Writing - original draft.
Hongyang Dong and Xiaowei Zhao: Supervision;
\textbf{Funding} This work is supported by China Scholarship of Council 202006370101.

\bibliographystyle{elsarticle-num}
\bibliography{reference}

\end{document}